\RequirePackage[tbtags]{amsmath}
\documentclass[Phys]{SciPost}
\usepackage[T1]{fontenc}
\usepackage{microtype}
\usepackage{amsthm}
\usepackage[bitstream-charter]{mathdesign}
\usepackage{mathtools,dsfont}
\usepackage{xurl}
\usepackage{comment}

\DeclareSymbolFont{usualmathcal}{OMS}{cmsy}{m}{n}
\DeclareSymbolFontAlphabet{\mathcal}{usualmathcal}
\hypersetup{
	unicode=true,
	colorlinks=true,
	linkcolor={red!50!black},
	citecolor={blue!50!black},
	urlcolor={blue!80!black},
	pdfauthor={Enrico M. Malatesta and Gianmarco Perrupato}
}
\allowdisplaybreaks
\newcommand{\scipostfrontmatter}[1]{%
	\begin{center}
		{\Large\bfseries #1\par}
	\end{center}
	\begin{center}
		Enrico M. Malatesta\textsuperscript{1, 2$\star$} and
		Gianmarco Perrupato\textsuperscript{1}
	\end{center}
	\begin{center}
		\textbf{1} Department of Computing Sciences, Bocconi University, 20136 Milan, Italy  \\[0.4em]
		\textbf{2} Bocconi Institute for Data Science and Analytics (BIDSA), Bocconi University, 20136 Milan, Italy
	\end{center}
}

\newcommand{\scipostcontents}{%
	\setcounter{tocdepth}{2}%
	\par\vspace{10pt}
	\noindent\rule{\textwidth}{1pt}
	\tableofcontents
	\noindent\rule{\textwidth}{1pt}
	\par\vspace{10pt}
}

\newcommand{\safeincludegraphics}[2][]{%
	\IfFileExists{#2}{%
		\includegraphics[#1]{#2}%
	}{%
		\PackageWarningNoLine{shared-draft}{Figure not supplied: #2}%
		\begingroup
		\setlength{\fboxsep}{8pt}%
		\fbox{\parbox[c][0.22\linewidth][c]{%
				\dimexpr0.92\linewidth-2\fboxsep-2\fboxrule\relax}{%
				\centering\textbf{Figure not supplied}\\[0.8em]
				{\footnotesize\nolinkurl{#2}}}}%
		\endgroup
	}%
}

\usepackage{bbm,xfrac,tabularx,booktabs}
\usepackage[linesnumbered,ruled,vlined]{algorithm2e}
\DontPrintSemicolon      
\SetAlgoNoEnd            
\SetAlgoNoLine           
\usepackage{upgreek}

\newtheorem*{prop*}{Proposition}
\newcommand{\dd}[1]{\mathrm{d}#1}
\usepackage{comment}
\usepackage{tikz}
\usetikzlibrary{patterns,decorations,arrows,shapes.geometric,arrows,mindmap,backgrounds,positioning,positioning,fit,backgrounds,positioning,arrows,matrix,calc}
\usetikzlibrary{shapes,backgrounds,mindmap,shadows,shapes.geometric,topaths,arrows,pgfplots.groupplots,fadings,calc,decorations.markings,positioning,chains,fit}
\tikzfading[name=fade l,left color=transparent!100,right color=transparent!0]
\tikzfading[name=fade r,right color=transparent!100,left color=transparent!0]
\tikzfading[name=fade d,bottom color=transparent!100,top color=transparent!0]
\tikzfading[name=fade u,top color=transparent!100,bottom color=transparent!0]
\usepackage{braket}
\usepackage{pgfplotstable}
\usepackage{enumitem}

\usepackage{ifthen}

\pgfplotsset{compat=1.17,compat/show suggested version=false}

\newdimen\nodeSize
\newdimen\nodeDist
\tikzset{position/.style args={#1:#2 from #3}{at=(#3.#1), anchor=#1+180, shift=(#1:#2)}}

\newcommand{\beq}{\begin{equation}}
	\newcommand{\eeq}{\end{equation}}
\newcommand{\beqa}{\begin{eqnarray}}
	\newcommand{\eeqa}{\end{eqnarray}}

\newcommand{\<}{\langle}
\renewcommand{\>}{\rangle}

\def\<{\langle}
\def\>{\rangle}

\DeclareMathOperator*{\argmin}{arg\,min}
\hypersetup{pdftitle={Multi-Overlap Gaps beyond Replica Symmetry}}

\begin{document}
	
	\scipostfrontmatter{A Quenched Theory of Multi-Overlap Gaps}

	
	
	
	
	
	\section*{Abstract}
	\begingroup\bfseries
	
	The multi-overlap gap property ($m$-OGP) links the geometry of solution spaces in random constraint satisfaction problems to the failure of entire classes of algorithms. Here we develop a quenched theory of multi-overlap gaps in the symmetric binary perceptron. To locate the onset of the $m$-OGP, we study \emph{cliques}, namely groups of $m$ solutions in which every pair has the same overlap. Going beyond previous estimates based on the average number of such cliques, we investigate their number and organization in a typical instance. We show that while typical solutions are frozen, the space of cliques exhibits the phenomenology of a random first-order transition, with distinct dynamical and static glass transitions. Our theory resolves an apparent inconsistency in previous annealed estimates, which can increase with $m$ even though the OGP threshold itself is provably non-increasing. Remarkably, we predict that the threshold reaches its large-$m$ limit already at a finite clique size. The resulting prediction can lie strictly below the annealed bound, providing a sharper benchmark for algorithmic performance.
	
	\par\endgroup
	
	\scipostcontents
	
	\section{Introduction}
	\label{sec:intro}
	
	Understanding the origin of algorithmic hardness in random
	constraint-satisfaction problems (CSPs) is a central goal of both statistical physics and theoretical computer science. The statistical-physics approach equips the solution space with a probability measure and studies its properties in the thermodynamic limit. For a problem with $N$ variables and
	$P$ constraints, this corresponds to $N,P\to\infty$ at fixed constraint density $\alpha=P/N$. As $\alpha$ varies, the measure undergoes phase transitions associated with changes in the organization of typical solutions, meaning the configurations that carry most of the measure’s probability mass. Since the pioneering studies of random satisfiability~\cite{monasson1999determining,Me_zard_2002,mezard2002random,mezard2005clustering,achlioptas2006solution,Krzakala2007Gibbs}, a guiding question has been whether, and how, these geometric changes explain the limitations of efficient algorithms.
	
	Binary perceptrons are a prototypical example. Over a range of constraint densities they have exponentially many solutions, yet typical solutions under the uniform measure have a frozen one-step replica-symmetry-breaking (1RSB) structure: they are isolated, at Hamming distance of order $N$ from any other solution~\cite{HuangKabashima2014}. For the symmetric binary perceptron studied here, this picture has been established rigorously~\cite{AubinPerkinsZdeborova2019,PerkinsXu2021,AbbeLiSly2021}.

	Isolation has been conjectured to make typical solutions hard to find, but several solvers nevertheless find solutions in polynomial time~\cite{BraunsteinZecchina2006,BaldassiBraunsteinBrunelZecchina2007}. The tension is resolved by recognizing that algorithms need not sample uniformly: their dynamics may reach rare, dense regions of solutions whose geometry differs from that of typical ones (see Ref.~\cite{ZecchinaPerrupato2026} for a recent review). Large-deviation methods have been developed to characterize these regions~\cite{baldassi2015subdominant,baldassi2016unreasonable, baldassi2023typical, BaldassiShaping, Relu, BaldassiUnveiling, malatesta2023high,damien2026finding}, and changes in their connectivity have been linked to the failure of the solvers considered. 
	
	A complementary line of research establishes rigorous connections between specific geometric properties of the solution space and the failure of whole classes of algorithms. The most prominent of these properties is the multi-overlap gap property ($m$-OGP)~\cite{gamarnik2017limits,gamarnik2021overlap,gamarnik2022algorithms,gamarnik2025turing}. Suitable ensemble versions of the $m$-OGP rule out \emph{stable} algorithms, whose output changes little under a small perturbation of the instance. For the symmetric binary perceptron, although the stability of some of the best known efficient algorithms, including the Bansal--Spencer algorithm, remains an open question, the large-$m$ OGP threshold has been conjectured to coincide asymptotically with the algorithmic threshold in the small-margin limit~\cite{gamarnik2022algorithms}.
	
	These conjectures have recently received independent support from complexity theory: average-case hardness of the symmetric binary perceptron in suitable regimes follows from worst-case hardness assumptions on approximate shortest-vector problems on lattices~\cite{VafaVaikuntanathan2025}.
	
	The $m$-OGP has a simple geometric meaning: there is an interval of overlaps such that no set of $m$ solutions (that we call $m$--\emph{cliques}) have all their pairwise overlaps inside it. Every $m$-clique then contains at least one pair that is either too close or too far apart. The definition implies a monotonicity property. If the $m$-OGP holds, then the $m'$-OGP holds for every $m'>m$, because every $m'$-clique contains an $m$-clique. The density $\alpha_{\rm OGP}(m)$ at which the property sets in must therefore satisfy
	\begin{equation}
		\alpha_{\rm OGP}(m')\leq\alpha_{\rm OGP}(m),
		\qquad m'>m.
		\label{eq:monotonicityIntro}
	\end{equation}
	
	Several estimates of OGP thresholds violate Eq.~\eqref{eq:monotonicityIntro}~\cite{benedetti2025overlap,SciPostPhys.20.3.073}. Such estimates cannot coincide with the true thresholds for all $m$. They nevertheless remain useful as bounds. First-moment (annealed) computations provide sufficient conditions for the OGP and, combined with obstruction theorems, identify regimes in which stable algorithms fail. An interesting application of these ideas has recently emerged in cryptography, where the presence of an OGP in the space of collisions of single-layer neural networks has motivated their use as candidate collision-resistant hash functions~\cite{BenedettiEtAl2026CollisionPRX}. In a related setting, the OGP has been used to establish a rigorous exponential lower bound for online algorithms seeking extensive collisions~\cite{BenedettiEtAl2026SingleLayer}.
	
	Despite their usefulness, first-moment computations leave open the question of where the OGP actually sets in and how $m$-cliques are organized beyond the regime in which the annealed estimate is tight. In this work we address these questions for the symmetric binary perceptron (SBP). We compute the typical (quenched) entropy of equidistant cliques of $m$ solutions with mutual overlap $p$, using the replica method with replica symmetry broken \emph{between} cliques.
	
\begin{figure}[t]
		\centering
		\safeincludegraphics[width=0.85\linewidth]
		{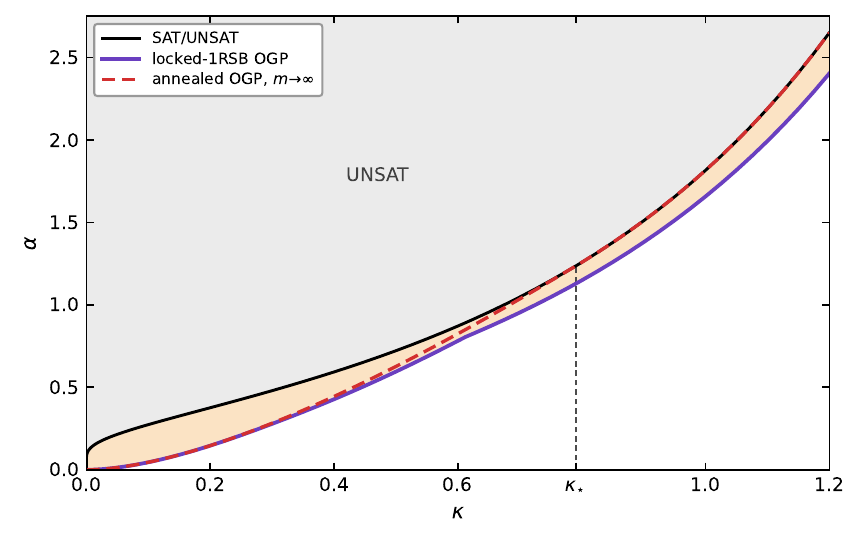}
		\caption{Phase diagram of the symmetric binary perceptron in the $(\kappa,\alpha)$ plane, where $\kappa$ is the margin and $\alpha$ the constraint density. The black line denotes the satisfiability threshold, above which no solutions exist (gray region). The dashed red and solid purple lines show, respectively, the annealed and quenched one-step replica symmetry breaking (1RSB) predictions for the OGP threshold in the limit $m\to\infty$. The orange region corresponds to the predicted satisfiable phase in which the OGP holds for sufficiently large $m$. The vertical dashed line marks the margin $\kappa_\star\simeq0.791$ at which the annealed estimate merges with the satisfiability threshold. The stability of the 1RSB solution is discussed in Sec.~\ref{sec:stabilityMain}.}
		\label{fig:alpha-ogp-vs-kappa}
	\end{figure}

	Our main result is summarized in Fig.~\ref{fig:alpha-ogp-vs-kappa}, which shows the predicted large-$m$ OGP threshold as a function of the margin $\kappa$. For small margins, the annealed and quenched predictions are remarkably close. As $\kappa$ increases, however, they progressively depart from each other. In particular, above a critical margin $\kappa_\star\simeq0.791$, the large-$m$ annealed estimate coincides with the satisfiability threshold and therefore becomes uninformative. The quenched computation, on the other hand, predicts a finite interval of constraint densities in which solutions exist but exhibit the OGP, throughout the range of margins explored.
	
	The physical origin of this discrepancy lies in the collective organization of cliques. We show that the annealed clique entropy coincides with the replica-symmetric (RS) one, whose breakdown signals the emergence of a nontrivial organization of cliques into states. Remarkably, while typical solutions of the SBP are frozen at all positive constraint densities, the space of cliques exhibits the phenomenology of a random first-order transition (RFOT)~\cite{KirkpatrickThirumalaiWolynes1989}, with distinct dynamical and static transitions.
	
	A particularly interesting feature of the resulting phase diagram is the emergence of a \emph{locked} phase, in which configurations belonging to different cliques within the same state are as close to each other as configurations belonging to the same clique. In this phase, the one-step replica symmetry breaking (1RSB) entropy reduces to the annealed entropy of a clique of effective, generally non-integer size. This simple observation allows us to understand how replica symmetry breaking restores the monotonicity of the OGP threshold and leads to the remarkable prediction that its large-$m$ limit is already reached at a finite clique size.
	
	Finally, we investigate the stability of the 1RSB solution and find that, in an intermediate range of margins, states of cliques become correlated and aggregate into larger clusters, requiring a more complex hierarchical description. A numerical solution of the full replica symmetry breaking equations in this regime suggests that, despite this qualitative change in the organization of cliques, the correction to the predicted OGP threshold is small.
	
	The paper is organized as follows. Section~\ref{sec:model} defines the model, the $m$-OGP and the clique entropy. Section~\ref{sec:annealed} presents the annealed estimate and shows where it fails. Section~\ref{sec:quenched} outlines the quenched computation. In particular we introduce the 1RSB ansatz on the $m-$cliques and we use it to compute the dynamical, static and locking transitions, as well as its stability. Section~\ref{sec:phaseDiagrams} presents the results, and Sec.~\ref{sec:conclusions} discusses them. The technical details are collected in the appendices. Appendix~\ref{sec:cliqueMonotonicity} establishes the monotonicity of the quenched clique entropy with respect to the clique size. Appendix~\ref{sec:replicaComputation} presents the replica computation of the clique entropy and the derivation of the transition lines. Appendix~\ref{sec:fullRSBInstability} derives the stability conditions of the RS and 1RSB solutions from the full-RSB equations. Finally, Appendix~\ref{sec:largeM} investigates the large-$m$ limit and presents the corresponding phase diagrams.
	
	\section{The symmetric binary perceptron}
	\label{sec:modelDef}
	
	Let $\boldsymbol{x}^{1},\dots,\boldsymbol{x}^{P}\in\mathds{R}^N$, with $P=\alpha N$, be vectors with i.i.d.\ standard Gaussian entries $x^\mu_i\sim\mathcal N(0,1)$. Given a margin $\kappa>0$, the symmetric binary perceptron (SBP)~\cite{AubinPerkinsZdeborova2019} asks for a vertex of the hypercube, $\boldsymbol{w}\in\{\pm1\}^N$, such that
	\begin{equation}
		\left|\frac{\boldsymbol{w}\cdot\boldsymbol{x}^{\mu}}{\sqrt{N}}\right|\leq\kappa
		\qquad\forall\,\mu\in[P].
		\label{eq:SBP}
	\end{equation}
	These constraints define a discrepancy-minimization problem~\cite{Spencer1985Discrepancy,BansalSpencer2020Balancing}. Think of $N$ objects, object $i$ carrying $P$ attributes $x^1_i,\dots,x^P_i$. The SBP asks for a partition of the objects into two groups, $w_i=\pm1$, such that, for every attribute, the two group totals differ by at most $\kappa\sqrt N$:
	\begin{equation}
		\left|\sum_{i:w_i=+1}x_i^{\mu}-\sum_{i:w_i=-1}x_i^{\mu}\right|\leq\kappa\sqrt{N}.
	\end{equation}
	The two groups need not have the same size. For $P=1$ the problem reduces to number partitioning~\cite{Mertens1998NumberPartitioning,Mertens2001NumberPartitioning}. For a given realization of the patterns (the quenched disorder), the number of solutions is
	\begin{equation}
		\mathcal{Z}=\sum_{\boldsymbol{w}\in\{\pm1\}^N}\prod_{\mu=1}^P
		\Theta\!\left(\varphi\!\left(\frac{\boldsymbol{w}\cdot\boldsymbol{x}^{\mu}}{\sqrt{N}}\right)\right),
		\qquad \varphi(h)=\kappa-|h|,
		\label{eq:Zsingle}
	\end{equation}
	where $\Theta$ is the Heaviside step function. In the thermodynamic limit, typical solutions are mutually orthogonal and the free entropy is given by its
	first moment~\cite{AubinPerkinsZdeborova2019,AbbeLiSly2021}:
	\begin{equation}
		\lim_{N\to\infty}\frac1N\log\mathcal Z
		=\lim_{N\to\infty}\frac1N\log\mathds E\mathcal Z
		=\log2+\alpha\log\operatorname{erf}\!\left(\frac{\kappa}{\sqrt2}\right),
		\label{eq:singleEntropy}
	\end{equation}
	where $\mathds E$ denotes the average over the disorder and the first equality holds in probability. The entropy vanishes at the satisfiability (SAT/UNSAT) threshold
	\begin{equation}
		\alpha_{\rm SAT}(\kappa)=-\frac{\log2}{\log\operatorname{erf}\left(\kappa/\sqrt2\right)}.
		\label{eq:alphaSATmain}
	\end{equation}
	above which no solutions exists with high probability.
	
	\section{Overlap gaps and clique entropy}
	\label{sec:model}
	
	\subsection{The overlap gap property}
	\label{sec:OGP}
	
	In the following, we denote the (normalized) overlap between two configurations as $\boldsymbol{w}\cdot\boldsymbol{w}'/N$. For a fixed disorder realization $\mathcal D=\{\boldsymbol x^\mu\}_{\mu=1}^P$, let $\mathcal S_m(p,\epsilon;\mathcal D)$ be the set of $m$-tuples $(\boldsymbol{w}^1,\dots,\boldsymbol{w}^m)$ such that
	\begin{enumerate}
		\item every $\boldsymbol{w}^a$, $a\in[m]$, satisfies the constraints~\eqref{eq:SBP};
		\item every pair $a\neq b$ has overlap $p<\boldsymbol{w}^a\cdot\boldsymbol{w}^b/N<p+\epsilon$.
	\end{enumerate}
	We call such a tuple an \emph{$m$-clique} with overlap $p$. The $m$-OGP holds if there exist $p$ and $\epsilon>0$ such that
	\begin{equation}
		\lim_{N\to\infty}\mathbb P
		\bigl[\mathcal S_m(p,\epsilon;\mathcal D)\neq\varnothing\bigr]=0,
		\label{eq:OGPcondition}
	\end{equation}
	with $\mathbb P$ the probability over the disorder. We denote by $\alpha_{\rm OGP}(m)$ the smallest density above which the $m$-OGP holds.
	
	The algorithmic relevance of the OGP stems from its role as a barrier to \emph{stable} algorithms~\cite{gamarnik2021overlap,gamarnik2025turing}. Viewing an algorithm as a map from instances to configurations, stability means that a small perturbation of the disorder typically induces a small change in the output. Examples of stable algorithms include approximate message passing (AMP) algorithms with a bounded number of iterations and finite-time Langevin dynamics in mean-field spin glasses~\cite{GamarnikJagannath2021AMP, GamarnikJagannathWein2024Hardness}. In the context of binary perceptrons, stability has been rigorously established for the Kim--Roche algorithm in the asymmetric model~\cite{gamarnik2022algorithms}. For the SBP, efficient algorithms such as the Bansal--Spencer algorithm and the multiscale majority algorithm of Abbe, Li and Sly are also expected to be stable, although a rigorous proof is still lacking~\cite{gamarnik2022algorithms,gong2026stable}.
	
	Since the obstruction applies for any fixed $m$ for which the appropriate ensemble $m$-OGP holds, it is natural to ask which clique size yields the strongest algorithmic barrier. The monotonicity property~\eqref{eq:monotonicityIntro} implies that increasing $m$ can only lower the density at which an overlap gap first appears. Consequently, the most informative threshold is obtained in the large-$m$ limit,
	\begin{equation}
		\lim_{m\to\infty}\alpha_{\rm OGP}(m)
		= \inf_{m\geq 2}\alpha_{\rm OGP}(m).
		\label{eq:OGPinfty}
	\end{equation}
	This observation motivates our particular interest in the large-$m$ limit, which we investigate throughout this work. In particular, we address whether the limiting threshold lies strictly below the satisfiability threshold and whether it is approached asymptotically or already attained at a finite clique size.
	
	\subsection{Annealed vs quenched estimation of the OGP}
	\label{sec:cliqueEntropy}
	
	To locate the OGP, we count $m$-cliques of solutions with a prescribed common overlap $p$. The partition function is
	\begin{equation}
		\mathcal{Z}_{m}(p)=\sum_{\{\boldsymbol{w}^a\}_{a=1}^m}\prod_{a=1}^m\prod_{\mu=1}^P
		\Theta\!\left(\varphi\!\left(\frac{\boldsymbol{w}^a\cdot\boldsymbol{x}^{\mu}}{\sqrt{N}}\right)\right)
		\prod_{a<b}\delta\!\left(p-\frac{\boldsymbol{w}^a\cdot\boldsymbol{w}^b}{N}\right),
		\label{eq:Zm}
	\end{equation}
	and its typical behavior is $\mathcal Z_m(p)\approx e^{mN\phi_m(p)}$, with the quenched clique entropy density being
	\begin{equation}
		\phi_m(p)=\lim_{N\to\infty}\frac{1}{mN}\mathds E\log\mathcal Z_m(p).
		\label{eq:phiQuenched}
	\end{equation}
	By Jensen's inequality it is bounded from above by the annealed entropy,
	\begin{equation}
		\phi_m(p)\leq\phi_m^{\rm Ann}(p)=\lim_{N\to\infty}\frac{1}{mN}\log\mathds E\mathcal Z_m(p).
		\label{eq:phiAnnealed}
	\end{equation}
	Let $\alpha_m(p)$ be the density at which $\phi_m(p)$ vanishes. At $p=0$, the members of a clique are orthogonal, as typical solutions drawn according to the uniform distribution, implying that the free entropy of the clique, $\phi_m(p=0)$, is equal to the free entropy of single solutions \eqref{eq:singleEntropy}. In particular, $\alpha_m(0)=\alpha_{\rm SAT}$. As $p\to1$ the clique collapses onto a single solution, and one finds $\phi_m(1)=\phi_m(0)/m$, which is positive throughout the SAT phase. An $m$-OGP inside the satisfiable phase therefore appears when $\alpha_m(p)$ has an interior minimum below $\alpha_{\rm SAT}$:
	\begin{equation}
		\label{eq:GlobalMinOGP}
		\alpha_{\rm OGP}(m)=\min_{0<p<1}\alpha_m(p) \,.
	\end{equation}
	Equivalently, the OGP transition $\alpha_{\rm OGP}(m)$ and the overlap at which a gap opens for the first time $p_{\rm OGP} \equiv \argmin_{0<p<1}\alpha_m(p)$, can be found by solving the equations
	\begin{subequations}
		\begin{align}
			\phi_m(p)&=0\,, \\
			\partial_p\phi_m(p)&=0 \,.
		\end{align}
		\label{eq:OGPtangency}
	\end{subequations}
	This construction applied to $\phi_m^{\rm Ann}$ gives the annealed estimate of the OGP $\alpha^{\rm Ann}_{\rm OGP}(m)$. By Markov's inequality, cliques are absent with high probability wherever $\phi_m^{\rm Ann}(p)<0$, so $\alpha^{\rm Ann}_{\rm OGP}(m)$ is a rigorous upper bound on $\alpha_{\rm OGP}(m)$. The quenched entropies obey a monotonicity constraint that the annealed ones need not satisfy. Let $\mathcal N_m(p)=Z_m(p)/m!$ be the number of distinct $m$-cliques. A form of the Kruskal--Katona theorem~\cite{Frankl1984} gives, for every $N$ and every disorder realization (App.~\ref{sec:cliqueMonotonicity}),
	\begin{equation}
		\mathcal N_m(p)^{1/m}\geq\mathcal N_{m+1}(p)^{1/(m+1)}
		\qquad\Longrightarrow\qquad
		\phi_m(p)\geq\phi_{m+1}(p).
		\label{eq:cliqueMonotonicitymain}
	\end{equation}
	Hence $\alpha_m(p)$, and with it the quenched OGP estimate, is non-increasing in $m$, consistently with Eq.~\eqref{eq:monotonicityIntro}. The annealed entropy takes the disorder average before the logarithm and is not bound by Eq.~\eqref{eq:cliqueMonotonicitymain}, as shown in detail in the next section. 
	\subsection{The annealed OGP estimate and its breakdown}
	\label{sec:annealed}
	
\begin{figure}[t]
		\centering
		\safeincludegraphics[width=0.8\linewidth]{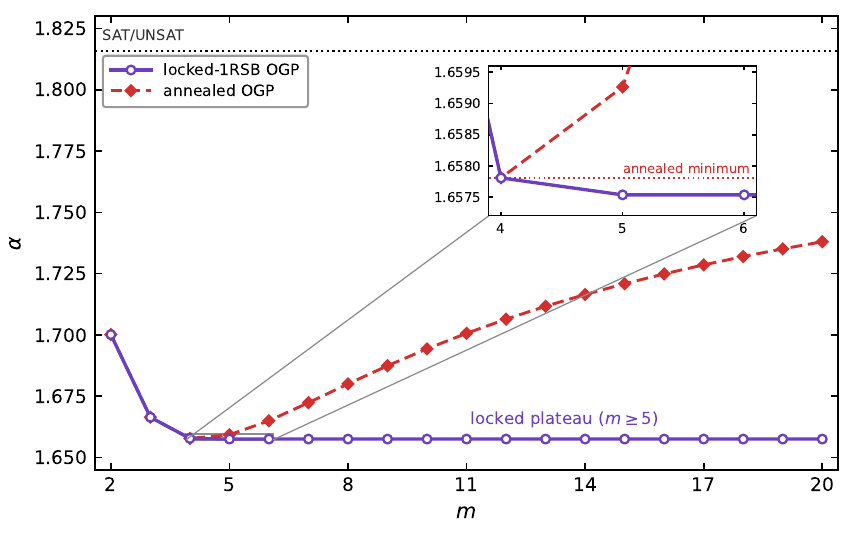}
		\caption{OGP threshold estimates as a function of the clique size $m$ at $\kappa=1$. Red diamonds (dashed line): annealed estimate, which coincides with the RS one. Purple squares (solid line): locked 1RSB estimate, Eq.~\eqref{eq:lockedEnvelopeMain}. The two coincide for $m=2,3,4$. For $m\geq5$ the annealed estimate turns upward, violating Eq.~\eqref{eq:monotonicityIntro}, while the locked estimate stays constant. Inset: the locked plateau lies slightly below the minimum of the annealed estimate over integer $m$, attained at $m=4$ (red dotted line), because the optimal effective clique size $y_\star$ is not an integer. Black dotted line: SAT/UNSAT threshold. Lines joining integer-$m$ points are guides to the eye.}
		\label{fig:ogp_vs_m_kappa1}
	\end{figure}

	The annealed clique entropy is computed in App.~\ref{sec:replicaComputation}. It reads
	\begin{equation}
		\phi_m^{\rm Ann}(p)=
		-\frac{1+(m-1)p}{2}\,\hat p
		+\frac1m\log\int Dx\,\bigl[2\cosh(\sqrt{\hat p}\,x)\bigr]^m
		+\frac{\alpha}{m}\log\int Dx\,\mathcal K(\sqrt{p} x, 1-p)^m,
		\label{eq:phiAnnMain}
	\end{equation}
	where $Dx$ is the standard Gaussian measure, and
	\begin{equation}
		\mathcal K(\mu, \Delta)  = 	\int Dz\,\Theta\left(\varphi(\mu+\sqrt{\Delta}\,z)\right) = \frac{1}{2}\left[ \mathrm{erf}\left(\frac{\mu +\kappa}{\sqrt{2\Delta}}\right) -\mathrm{erf} \left(\frac{\mu -\kappa}{\sqrt{2\Delta}}\right)   \right]\,. 
		\label{eq:KpMain}
	\end{equation}
	$\hat p$ is the Lagrange multiplier enforcing the overlap $p$, and is obtained by maximizing the right hand side of~\eqref{eq:phiAnnMain}, i.e. by solving the implicit equation
	\begin{equation}
		\label{eq::ph_annealed_SPE_main}
		p=
		\frac{\displaystyle\int Dx\,\left[2\cosh\left(\sqrt{\hat p}\,x\right)\right]^m
			\tanh^2\left(\sqrt{\hat p}\,x\right)}
		{\displaystyle\int Dx\,\left[2\cosh\left(\sqrt{\hat p}\,x\right)\right]^m}.
	\end{equation}
	Figure~\ref{fig:ogp_vs_m_kappa1} shows $\alpha^{\rm Ann}_{\rm OGP}(m)$ at $\kappa=1$ (red diamonds). The estimate decreases up to $m=4$ and then turns upward, in contradiction with Eq.~\eqref{eq:monotonicityIntro}. For $m\geq5$ the first moment is therefore not tight. The same behavior is found at other margins (Fig.~\ref{fig:sm-alpha-ogp-vs-m} in App.~\ref{sec:replicaComputation}).
	The limit $m\to\infty$ of the annealed entropy can be taken explicitly (see App.~\ref{sec:replicaComputation} for details) and reads:
	\begin{equation}
		\phi_\infty^{\rm Ann}(p)=\mathcal H\!\left(\frac{1+\sqrt p}{2}\right)
		+\alpha\log\operatorname{erf}\!\left(\frac{\kappa}{\sqrt{2(1-p)}}\right).
		\label{eq:phiAnnInfMain}
	\end{equation}
	where $\mathcal{H}(q)$ is the binary entropy function $\mathcal H(q)=-q\log q-(1-q)\log(1-q)$. At $p=0$ this is the single-solution entropy~\eqref{eq:singleEntropy}. For small $\kappa$, the zero $\alpha^{\rm Ann}_\infty(p)$ of Eq.~\eqref{eq:phiAnnInfMain} has a minimum at $p>0$ below $\alpha_{\rm SAT}(\kappa)$. As $\kappa$ grows the minimizer moves continuously to $p=0$, which it reaches at the margin $\kappa_\star$. This special value of the margin $\kappa_\star$ can be found by imposing that $\partial_p\alpha^{\text{Ann}}_{\infty}(p)|_{p=0}=0$ and gives
	\begin{equation}
		\kappa_{\star}e^{-\kappa_{\star}^2/2}\log2
		+\sqrt{\frac{\pi}{2}}\operatorname{erf}\!\left(\frac{\kappa_{\star}}{\sqrt2}\right)
		\log\operatorname{erf}\!\left(\frac{\kappa_{\star}}{\sqrt2}\right)=0,
		\qquad
		\kappa_\star\simeq0.790995.
		\label{eq:kappaStarMain}
	\end{equation}
	Therefore for $\kappa\geq\kappa_\star$ the $m\to\infty$ annealed OGP estimate coincides with $\alpha_{\rm SAT}$ and carries no information. In this case, a nontrivial annealed bound then survives only at finite $m$, as in Fig.~\ref{fig:ogp_vs_m_kappa1}, and the best bound is attained at the integer \(m\) corresponding to the lowest point of the curve. This non-monotonicity implies that the geometry of cliques in general is not described by a first moment computation. In the next section, we explain why, by doing a quenched study of cliques thermodynamics. 
	
	\section{Quenched computation of the clique entropy}
	\label{sec:quenched}
	
	To understand the origin of the breakdown of the annealed approximation, we now investigate how cliques are organized in a typical realization of the disorder. To this end, we consider the uniform measure over all $m$-cliques with a prescribed mutual overlap $p$.
	
	A useful starting point is the limit $p=1$, where each clique reduces to a single solution. As discussed in the introduction, the uniform measure over solutions of the SBP exhibits a frozen 1RSB structure at all positive constraint densities in the satisfiable phase~\cite{AubinPerkinsZdeborova2019,Malatesta_2026}. It is then natural to ask how this organization evolves as $p$ decreases from unity. Can cliques themselves organize into states? If so, how does this organization affect their entropy and the location of the OGP threshold?
	
	To address these questions, we compute the quenched clique entropy $\phi_m(p)$ in Eq.~\eqref{eq:phiQuenched} using the replica method. We outline here the main steps of the computation and their physical interpretation, leaving the details to Apps.~\ref{sec:replicaComputation} and~\ref{sec:fullRSBInstability}.

	\subsection{Replicated cliques and replica symmetry}
	\label{sec:replicatedCliques}
	
	We use the replica trick,
	\begin{equation}
		\phi_m(p)=\lim_{N\to\infty}\lim_{n\to0}\frac{1}{mNn}\log\mathds E\mathcal Z_m(p)^n.
		\label{eq:replicaTrickMain}
	\end{equation}
	Each of the $n$ replicas is a whole clique. We call clones the configurations in each clique. The replicated system has $nm$ configurations $\boldsymbol w^s_a$, with replica index $s\in[n]$ and clone index $a\in[m]$. Because the disorder is Gaussian, the average reduces the problem to a saddle point over the overlap matrix
	\begin{equation}
		Q^{st}_{ab}=\frac{\boldsymbol w^s_a\cdot\boldsymbol w^t_b}{N} \,,
		\label{eq:QmatrixMain}
	\end{equation}
	and its conjugate $\widehat Q^{st}_{ab}$ (see Eq.~\eqref{eq:ReplicatedAction}). The diagonal blocks $s=t$ are fixed by the clique constraint and similarly $Q_{aa}^{ss} = 1$ because $\boldsymbol{w}_a^s \in \{\pm\}^N$:
	\begin{equation}
		Q^{ss}_{ab}=\delta_{ab}+(1-\delta_{ab})\,p\,.
	\end{equation}
	The order parameters are therefore $Q_{st}^{ab}$ with  $s\ne t$, i.e. the overlaps between different cliques.
	
	Two symmetries constrain the ansatz. The first is the \emph{permutation symmetry} of the members of each clique. We assume that it is preserved, so that $Q^{st}_{ab}$ with $s\neq t$ does not depend on $a,b$. The possible breaking of this symmetry will be investigated in a separate work.
	
	The second is the \emph{inversion symmetry} $\boldsymbol w\mapsto-\boldsymbol w$: if $\boldsymbol w$ solves Eq.~\eqref{eq:SBP}, so does $-\boldsymbol w$. This implies that the smallest overlap between replicas vanishes \cite{AubinPerkinsZdeborova2019}.
	
	In the \emph{replica symmetric} (RS) ansatz all pairs of replicas are equivalent, $Q^{st}_{ab}=q_0$ for $s\neq t$. Inversion symmetry forces $q_0=0$, and with $q_0=\hat q_0=0$ the replicated action factorizes over replicas. The RS clique entropy is therefore \emph{identical} to the annealed one, $\phi_m^{\rm RS}=\phi_m^{\rm Ann}$. Consequently: (i)~the annealed estimate is exact as long as the RS saddle is the equilibrium one; (ii)~the non-monotonicity of Fig.~\ref{fig:ogp_vs_m_kappa1} is a signature of replica symmetry breaking between cliques. RS can break continuously, through the de~Almeida--Thouless (dAT) instability~\cite{deAlmeidaThouless1978}, or discontinuously, through a 1RSB transition that precedes it.
	
	\subsection{One-step RSB in clique space}
	\label{sec:1RSBmain}
	
	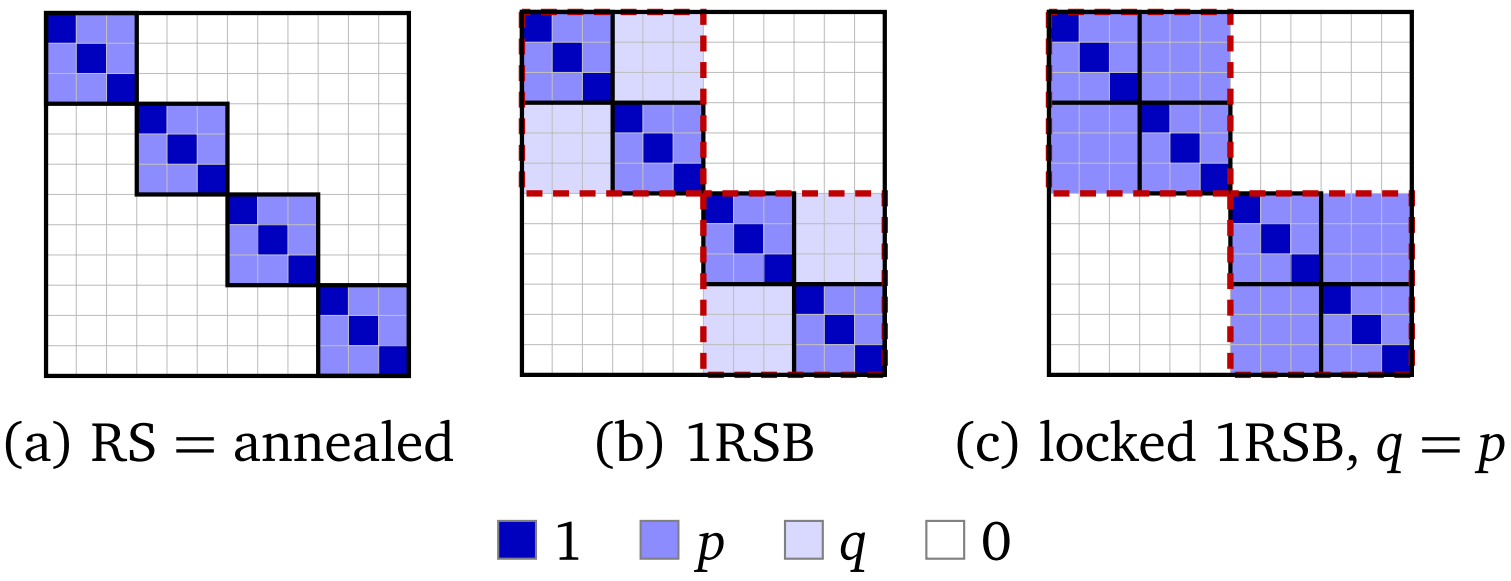
\begin{figure}[t]
		\centering
		\colorlet{colD}{blue!75!black}%
		\colorlet{colP}{blue!45}%
		\colorlet{colQ}{blue!15}%
		\newcommand{\overlapmatrix}[1]{%
			\begin{tikzpicture}[x=0.2cm,y=0.2cm]
				\foreach \i in {0,...,11}{\foreach \j in {0,...,11}{%
						\pgfmathtruncatemacro{\ci}{div(\i,3)}%
						\pgfmathtruncatemacro{\cj}{div(\j,3)}%
						\pgfmathtruncatemacro{\gi}{div(\i,6)}%
						\pgfmathtruncatemacro{\gj}{div(\j,6)}%
						\def\col{white}%
						\ifnum\gi=\gj \ifnum#1>0 \def\col{colQ}\ifnum#1=2 \def\col{colP}\fi\fi\fi
						\ifnum\ci=\cj \def\col{colP}\fi
						\ifnum\i=\j \def\col{colD}\fi
						\fill[\col] (\j,-\i) rectangle ++(1,-1);
				}}
				\draw[gray!50,very thin,step=1] (0,-12) grid (12,0);
				\foreach \c in {0,...,3}{\draw[thick] (3*\c,-3*\c) rectangle ++(3,-3);}
				\ifnum#1>0 \foreach \g in {0,1}{\draw[very thick,densely dashed,red!75!black] (6*\g,-6*\g) rectangle ++(6,-6);}\fi
				\draw[thick] (0,0) rectangle (12,-12);
		\end{tikzpicture}}%
		\newcommand{\legendsquare}[1]{\tikz\fill[#1,draw=gray] (0,0) rectangle (0.25,0.25);}%
		\begin{tabular}{ccc}
			\overlapmatrix{0} & \overlapmatrix{1} & \overlapmatrix{2}\\[2pt]
			(a) RS $=$ annealed & (b) 1RSB & (c) locked 1RSB, $q=p$
		\end{tabular}\\[6pt]
		\legendsquare{colD}~$1$\quad
		\legendsquare{colP}~$p$\quad
		\legendsquare{colQ}~$q$\quad
		\legendsquare{white}~$0$
		\caption{Block structure of the overlap matrix $Q^{st}_{ab}$ of the $nm$ replicated configurations, drawn for $n=4$ replicas of cliques of size $m=3$. Solid squares enclose the cliques, whose internal overlap $p$ is fixed. In (b) and (c) dashed squares enclose the one-step groups, here of $y/m=2$ cliques (integer sizes are used only for illustration; they are continued analytically when $n\to0$). (a) RS: the inter-clique overlap vanishes by inversion symmetry, and the entropy is the annealed one. (b) 1RSB: cliques in the same group have overlap $q$. (c) Locked 1RSB: $q=p$, so each group is itself an equidistant clique of $y$ configurations.}
		\label{fig:Qmatrices}
	\end{figure}
	
	In the 1RSB ansatz the $n$ cliques are divided into groups of $y/m$ cliques. We use the unnormalized breaking parameter $y$, which counts the configurations in a group and ranges over $0<y\leq m$. Members of cliques in the same group have overlap $q$, and members of cliques in different groups have overlap $q_0$ (Fig.~\ref{fig:Qmatrices}b). The subspace $q_0=\hat q_0=0$ is self-consistent for the SBP and is the only one compatible with inversion symmetry. As shown in Appendix~\ref{sec:symmetric1RSB} the free entropy therefore reads
	\begin{subequations}
		\label{eq:phi1RSBmain}
		\begin{align}
			\phi_m^{\rm 1RSB}&=-\frac{1+(m-1)p}{2}\,\hat p+\frac{m-y}{2}\,q\hat q
			+\frac1y\log\int Dx\,Z_S(x)^{y/m}
			+\frac{\alpha}{y}\log\int Dx\,Z_E(x)^{y/m},\\
			Z_S(x)&=\int Dt\,\bigl[2\cosh\bigl(\sqrt{\hat p-\hat q}\,t+\sqrt{\hat q}\,x\bigr)\bigr]^m, \\
			Z_E(x)&=\int Dv\,\mathcal K\bigl(\sqrt{p-q}\,v+\sqrt q\,x,\,1-p\bigr)^m,
		\end{align}
	\end{subequations}
	At fixed $p$, the variational parameters are $\hat p$, $q$, $\hat q$ and $y$, subject to $0\leq q\leq p$ and $0\leq\hat q\leq\hat p$. The saddle-point equations are given in Eqs.~\eqref{eq::SPE_1RSB} and~\eqref{eq:sym1RSByEq}. Note that $q=\hat q=0$ is always a solution of the saddle-point equations, and it reproduces the annealed result.
	

	\subsection{Dynamical and static transitions}
	\label{sec:dynStatMain}
	
\begin{figure}[!t]
		\centering
		\safeincludegraphics[width=0.5\textwidth]{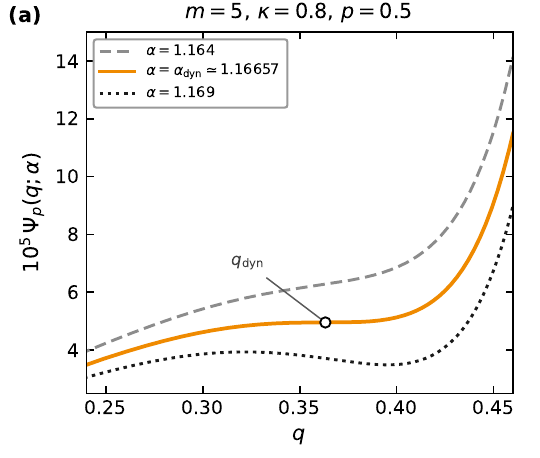}%
		\safeincludegraphics[width=0.5\textwidth]{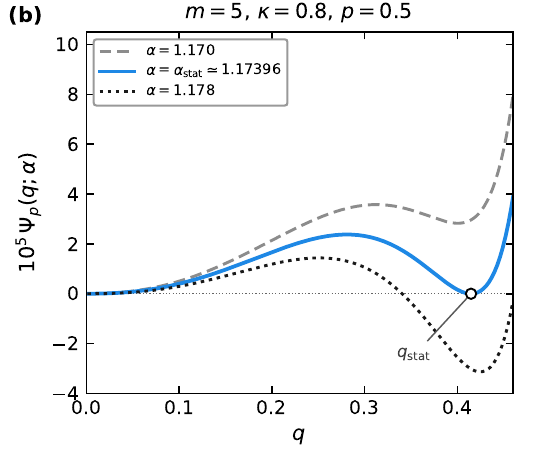}
		\caption{Plot of $\Psi_p(q;\alpha)$ as a function of $q$ for $m=5$, $\kappa=0.8$, and $p=0.5$.  (a) At
			$\alpha_{\rm dyn}\simeq 1.1665747$, a new non-trivial solution to the $y=m$ 1RSB saddle point equations appears with  $q_{\rm dyn}\simeq 0.36324$ (orange). For $\alpha < \alpha_{\rm dyn}$ (dashed gray curve), $\Psi$ is monotonic increasing. For $\alpha > \alpha_{\rm dyn}$ (dotted black curve) $\Psi$ has two additional distinct stationary points.  (b) Keeping increasing $\alpha$ one finds that the minimum of $\Psi$ touches zero at 
			$\alpha_{\rm stat}\simeq 1.1739620$ (blue), the corresponding value of $q$ being $q_{\rm stat}\simeq 0.41476$.}
		\label{fig:sm-psi-dynamic-static}
	\end{figure}

	As in mean-field glass models, the emergence of a 1RSB is detected by expanding the free entropy around the point $y=m$ where it reduces to the RS one~\cite{DeSantis1995,Monasson1995,FerrariLeuzzi2012}. Setting $y=m-\epsilon$ with $0<\epsilon\ll1$
	
	\begin{equation}
		\phi_m^{\rm 1RSB}(y=m-\epsilon)=\phi_m^{\rm Ann}+\epsilon\,\Psi+O(\epsilon^2),
		\qquad
		\Psi=-\left.\frac{\partial\phi_m^{\rm 1RSB}}{\partial y}\right|_{y=m}.
		\label{eq:PsiMain}
	\end{equation}
	The expression of the function $\Psi$ is given in Appendix~\ref{sec::static_dynamic_expansion}. The left-hand side is extremized with respect to all the order parameters $\hat p$, $q$ and $\hat q$. At first order, $\hat p$ satisfies the annealed saddle-point equation~\eqref{eq::ph_annealed_SPE_main}, while $q$ and $\hat q$ enforce the stationarity of $\Psi$, $\partial_q\Psi=\partial_{\hat q}\Psi=0$. 
	The annealed solution corresponds to $q = \hat q =0$. To see when a non-trivial 1RSB solution with $q \ne 0$ starts to exist, we fix $q$ and solve the remaining saddle point equations which are given in~\eqref{eq:endpointEntropicEquations}. This defines the function $\Psi_p(q; \alpha)$. Typical plots of $\Psi_p(q; \alpha)$ versus $q$ and for several values of $\alpha$ and fixed $p$ are given in Fig.~\ref{fig:sm-psi-dynamic-static}. Following these curves for increasing $\alpha$ one meets the following regimes.
	
	\begin{itemize}
		\item For $\alpha<\alpha_{\rm dyn}(p)$ (dashed gray curve in Fig.~\ref{fig:sm-psi-dynamic-static}a), $\Psi_p(q;\alpha)$ is monotonically increasing in $q$. The only stationary point is $q=0$: the only solution is the annealed one, and the cliques with overlap $p$ form a single state.
		\item At $\alpha=\alpha_{\rm dyn}(p)$ (orange curve) the curve develops an inflection point with horizontal tangent at $q=q_{\rm dyn}$,
		\begin{equation}
			\partial_q\Psi_p(q_{\rm dyn};\alpha_{\rm dyn})=\partial_q^2\Psi_p(q_{\rm dyn};\alpha_{\rm dyn})=0 .
			\label{eq:alphaDynMain}
		\end{equation}
		This is the \emph{dynamical transition}: $\alpha_{\rm dyn}(p)$ is the first value of $\alpha$ at which the $y=m$ 1RSB saddle-point equations admit a solution different from the annealed one.
		\item For $\alpha_{\rm dyn}(p)<\alpha<\alpha_{\rm stat}(p)$ (dotted black curve in Fig.~\ref{fig:sm-psi-dynamic-static}a and dashed gray curve in Fig.~\ref{fig:sm-psi-dynamic-static}b), the inflection point splits into a local maximum and a local minimum. The local minimum is the non-trivial 1RSB solution, and its value $\Psi_p>0$ gives a positive complexity $\Sigma=m^2\Psi_p$~\cite{monasson1999determining}. An exponential number of metastable states of cliques exist, but the equilibrium entropy is still the annealed one. This is the \emph{dynamical} 1RSB (d1RSB) phase.
		\item Upon increasing $\alpha$ the local minimum decreases. At $\alpha=\alpha_{\rm stat}(p)$ (blue curve in Fig.~\ref{fig:sm-psi-dynamic-static}b) it touches zero at $q=q_{\rm stat}$,
		\begin{equation}
			\Psi_p(q_{\rm stat};\alpha_{\rm stat})=\partial_q\Psi_p(q_{\rm stat};\alpha_{\rm stat})=0 .
			\label{eq:alphaStatMain}
		\end{equation}
		The complexity of the non-trivial solution vanishes, and it becomes degenerate with the annealed one. This is the \emph{static transition}.
		\item For $\alpha>\alpha_{\rm stat}(p)$ (dotted black curve in Fig.~\ref{fig:sm-psi-dynamic-static}b) the minimum is negative: the $y=m$ solution would have negative complexity, and the breaking parameter moves to $y<m$. The measure over cliques condenses on a subexponential number of states, and the entropy is given by a genuine 1RSB solution. This is the \emph{static} 1RSB (s1RSB) phase.
	\end{itemize}
	The scenario described above is that of a random first-order transition~\cite{KirkpatrickThirumalaiWolynes1989}. It implicitly assumes that the RS solution remains locally stable up to the static transition. However, the RS solution can also undergo a continuous instability at a density $\alpha_{\rm dAT}(p)$, determined by the de Almeida--Thouless (dAT) condition~\cite{deAlmeidaThouless1978} derived in App.~\ref{sec:fullRSBInstability}, Eq.~\eqref{eq:fullRSBRSCriterion}.
	
	When $\alpha_{\rm dAT}(p)<\alpha_{\rm stat}(p)$, the continuous instability preempts the static 1RSB transition, and a full-RSB phase is expected to emerge. Interestingly, this can happen even when metastable one-step states have already appeared. Both scenarios are realized in the phase diagrams discussed in Sec.~\ref{sec:phaseDiagrams}.
	
	The behavior of the dynamical and static transition lines in the high-overlap limit can be determined analytically (see Sec.~\ref{sec:alphaDynHighOverlap} for details):
	\begin{equation}
		\lim_{p\to1}\alpha_{\rm dyn}(p)=0,
		\qquad
		\lim_{p\to1}\alpha_{\rm stat}(p)=\alpha_{\rm SAT}(\kappa).
		\label{eq:pTo1Main}
	\end{equation}
	Both limits admit a simple physical interpretation. At $p=1$, all members of a clique coincide, and the problem reduces to the study of the uniform measure over individual solutions of the SBP. The vanishing of the dynamical threshold is consistent with the presence of a dynamical 1RSB phase at arbitrarily small positive densities~\cite{Malatesta_2026}. Moreover, since each typical state consists of a single solution, the complexity coincides with the solution entropy and vanishes only at the satisfiability threshold~\cite{AubinPerkinsZdeborova2019}, consistently with the second limit in Eq.~\eqref{eq:pTo1Main}.

	\subsection{Locking line}
	\label{sec:lockingMain}

	The overlap $q$ cannot exceed $p$. Following a 1RSB solution, it can happen, however, that $q$ reaches this upper bound, $q=p$ and consequently $\hat q=\hat p$. We call this a \emph{locked} 1RSB solution. Correspondingly, we call \emph{locking}, the line in the $(\alpha, p)$ plane for which $q=p$. In a locked phase, members of different cliques in the same group are as close to each other as members of the same clique: each group is itself an equidistant clique of $y$ configurations (Fig.~\ref{fig:Qmatrices}c). The free entropy on the locked phase reads (Sec.~\ref{sec:1RSBLocking})
	\begin{equation}
		\phi_{\rm lock}(p,y)=
		-\frac{1+(y-1)p}{2}\,\hat p
		+\frac1y\log\int Dx\,\bigl[2\cosh(\sqrt{\hat p}\,x)\bigr]^y
		+\frac{\alpha}{y}\log\int Dx\,\mathcal K(\sqrt{p} x, 1-p)^y,
		\label{eq:phiLockMain}
	\end{equation}
	where $\hat p$ is obtained by maximization of the right hand side. 
	Comparing with Eq.~\eqref{eq:phiAnnMain} gives the central identity
	\begin{equation}
		\phi_{\rm lock}(p,y)=\phi^{\rm Ann}_{y}(p),
		\label{eq:lockIsAnnealed}
	\end{equation}
	where the annealed clique entropy is continued analytically to real clique size $y$. The clique size $m$ does not appear explicitly in the expression of the locked free entropy, but enters only through the constraint
	\begin{equation}
		0<y\leq m \,.
	\end{equation}
	The 1RSB solution becomes locked when the left derivative of the free entropy with respect to $q$ vanishes at $q=p$ and $\hat q=\hat p$:
	\begin{equation}
		\label{eq:lockingMain}
		\left.\lim_{q\uparrow p}\partial_q\phi_m^{\rm 1RSB}\right|_{\hat q=\hat p}=0.    
	\end{equation}
	As shown in Appendix~\ref{sec:1RSBLocking}, this defines the locking line $\alpha_{\rm lock}(p)$. 
	
	\subsection{The OGP threshold within the 1RSB ansatz}
	
	At this point we can compute the OGP threshold within the 1RSB ansatz. Following the construction of Sec.~\ref{sec:cliqueEntropy}, we consider the line $\alpha_m(p)$ along which the 1RSB clique entropy vanishes and look for its minimum with respect to the intra-clique overlap $p$.
	
	A priori, there is no reason to expect this minimum to occur at any particular value of the inter-clique overlap $q$. Remarkably, our numerical investigations suggest that, whenever the OGP threshold departs from its annealed estimate, the minimum of the zero-entropy line occurs precisely on the locking line, where $q=p$ and $\hat q=\hat p$.
	
	The connection between locking and the OGP conditions in Eq.~\eqref{eq:OGPtangency} can be understood analytically. Consider a point on the locking line at which the clique entropy vanishes. Differentiating the locked free entropy with respect to $p$ and comparing the resulting expression with the left derivative of the 1RSB free entropy with respect to $q$, we find, for $0<y<m$,
	\begin{equation}
		\frac{d\phi_{\rm lock}}{dp}
		= -\frac{y-1}{m-y}
		\lim_{q\uparrow p}
		\left.\partial_q\phi_m^{\rm 1RSB}\right|_{\hat q=\hat p}.
		\label{eq:lockingOGPIdentity}
	\end{equation}
	The derivation is given in App.~\ref{app::lockedOGP}. Consequently, the locking condition automatically implies the stationarity of the clique entropy with respect to $p$. In other words, the zero-entropy line has a horizontal tangent where it intersects the locking line, precisely as required by the OGP conditions~\eqref{eq:OGPtangency}.
	
	This argument establishes only stationarity. Whether this point is the global minimum of $\alpha_m(p)$, as required by Eq.~\eqref{eq:GlobalMinOGP}, must be checked separately. Our numerical results suggest that this is indeed the case, as illustrated in Figs.~\ref{fig:phaseDiagramsM5}(b) and~\ref{fig:phaseDiagramsM5}(d).
	
	This connection between locking and the onset of the OGP considerably simplifies the computation of the threshold. Indeed, by Eq.~\eqref{eq:lockIsAnnealed}, the locked free entropy coincides with the annealed entropy of a clique of effective size $y$. The OGP threshold at fixed $y$ is therefore simply $\alpha_{\rm OGP}^{\rm Ann}(y)$. Optimizing over the admissible range of the breaking parameter gives
	\begin{equation}
		\alpha_{\rm OGP}^{\rm lock}(m)
		= \min_{0<y\leq m}\alpha_{\rm OGP}^{\rm Ann}(y).
		\label{eq:lockedEnvelopeMain}
	\end{equation}
	The locked estimate is the lower monotone envelope of the annealed estimate, continued to real clique sizes. It has three properties:
	\begin{enumerate}
		\item It is non-increasing in $m$, as required by Eq.~\eqref{eq:monotonicityIntro}, since increasing $m$ enlarges the domain of the minimization.
		\item It coincides with the annealed estimate as long as the minimizer sits at the boundary $y=m$, that is, while $\alpha^{\rm Ann}_{\rm OGP}$ is still decreasing.
		\item If the minimum over $y$ is attained at a finite $y_\star(\kappa)$, the threshold is independent of $m$ for all $m\geq m_\star=\lceil y_\star(\kappa)\rceil$:
		\begin{equation}
			\alpha^{\rm lock}_{\rm OGP}(m)=\alpha^{\rm Ann}_{\rm OGP}\bigl(y_\star(\kappa)\bigr),
			\qquad m\geq m_\star.
			\label{eq:lockedPlateauMain}
		\end{equation}
	\end{enumerate}
	
	\subsection{Stability of the one-step solution}
	\label{sec:stabilityMain}
	
	The 1RSB ansatz assumes that cliques are organized into states. A natural question is whether this description is sufficient, or whether a more complex hierarchical organization emerges. This can happen in two distinct ways~\cite{MontanariParisiRicciTersenghi2004}. In a \emph{Type-I instability}, distinct states become correlated and aggregate into larger clusters. In a \emph{Type-II instability}, also known as a Gardner instability~\cite{Gardner1985}, individual states fragment into substates. The two instabilities thus affect the overlap between states ($q_0$) and within states ($q$), respectively.
	
	We derive the corresponding stability criteria from the full-RSB equations in App.~\ref{sec:fullRSBInstability}, restricting our analysis to perturbations that preserve permutation symmetry within each clique. We denote the associated eigenvalues by $\Gamma_{\rm I}$ and $\Gamma_{\rm II}$, both of which must be negative for local stability.
	
	Of particular interest is the stability of the large-$m$ OGP threshold predicted by Eq.~\eqref{eq:lockedPlateauMain} and shown in Fig.~\ref{fig:alpha-ogp-vs-kappa}. Evaluating the two eigenvalues along the locked OGP solution, we find a non-monotonic dependence of its stability on the margin. While $\Gamma_{\rm II}$ remains negative throughout the range explored, $\Gamma_{\rm I}$ changes sign twice, at
	\begin{equation}
		\kappa_{\rm I}^{(1)}\simeq1.039,
		\qquad
		\kappa_{\rm I}^{(2)}\simeq2.167.
		\label{eq:kappaInstabilities}
	\end{equation}
	
	The locked solution is therefore locally stable at both small and large margins, while further replica symmetry breaking is required in the intermediate region. For this reason, we numerically solve the full-RSB equations for $m=5$ and $\kappa=1.1$, a representative value of the margin within the unstable region. Remarkably, close to the predicted OGP threshold, the solution develops a continuous hierarchy of overlaps while retaining a locked upper plateau. Despite this qualitative change in the organization of cliques, the correction to the one-step prediction of the OGP threshold appears to be very small. We refer the reader to App.~\ref{sec:fullRSBInstability} (Figs.~\ref{fig:fullRSBEntropy} and~\ref{fig:qxKappa1p1}) for a detailed discussion.
	
	\section{Phase diagrams}
	\label{sec:phaseDiagrams}
	
	Having established the different phases of the clique measure and their stability, we now investigate how they are organized in the $(p,\alpha)$ plane. In particular, we are interested in understanding in which phase the OGP emerges and how this depends on the margin $\kappa$.
	
\begin{figure}[!t]
		\centering
		\safeincludegraphics[width=\textwidth]{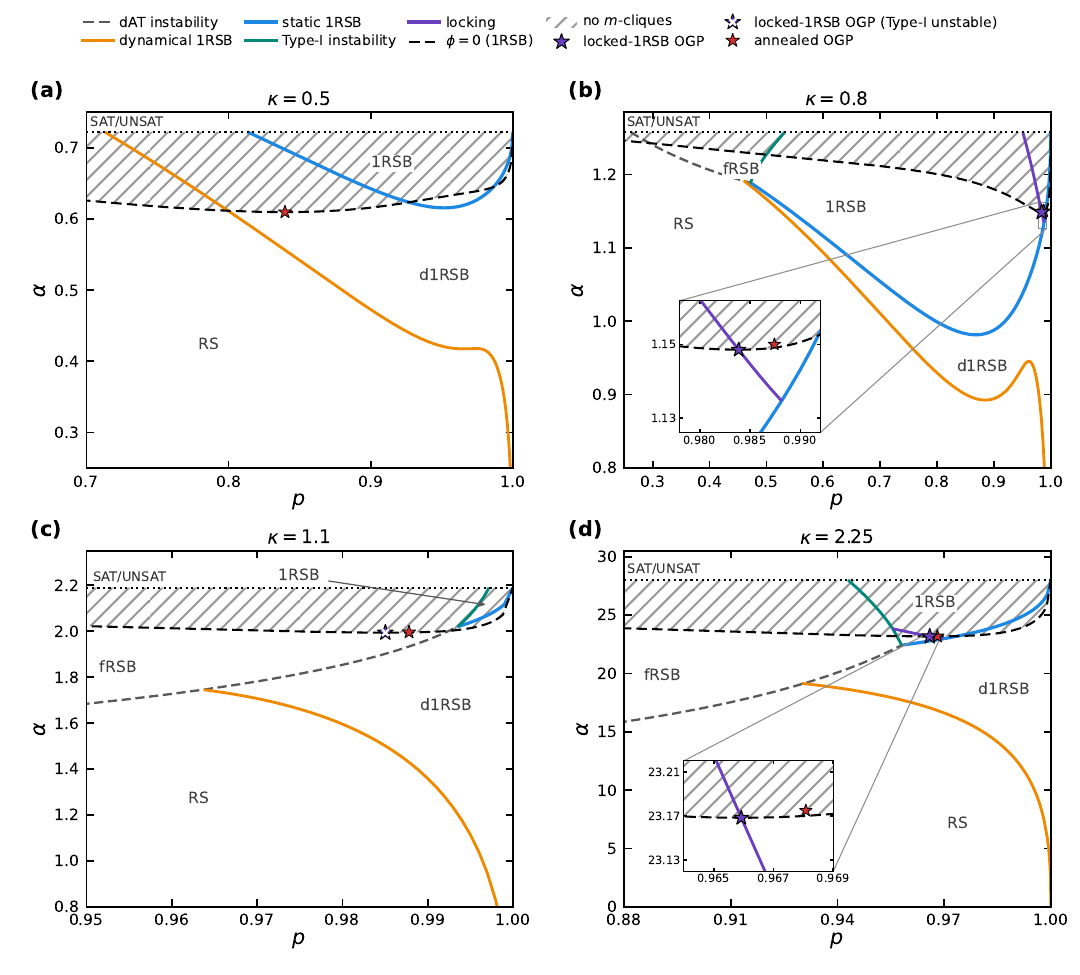}
		\caption{Phase diagrams of $m=5$ cliques in the $(p,\alpha)$ plane for (a) $\kappa=0.5$, (b) $\kappa=0.8$, (c) $\kappa=1.1$ and (d) $\kappa=2.25$. The dynamical, static and locking lines are obtained from Eqs.~\eqref{eq:alphaDynMain}, \eqref{eq:alphaStatMain} and~\eqref{eq:lockingMain}, respectively. The black dashed line marks the vanishing of the 1RSB clique entropy. The hatched region corresponds to overlaps for which the 1RSB calculation predicts the absence of $m$-cliques. The OGP threshold is given by the minimum of the dashed line, which in (b) and (d) lies precisely on the locking line (see insets). The red and purple stars denote the annealed and locked 1RSB estimates of the OGP threshold, respectively. The two estimates coincide in (a), while their small separation is highlighted in the insets of (b) and (d). In (c), the white cross indicates that the locked OGP solution is Type-I unstable. All 1RSB lines are shown only where $y\leq m$, and the locking line is restricted to its Type-I stable branch. The Type-II (Gardner) instability line is omitted, as its admissible portion below the SAT/UNSAT threshold lies entirely in the full-RSB region.}
		\label{fig:phaseDiagramsM5}
	\end{figure}

	Figure~\ref{fig:phaseDiagramsM5} shows the phase diagrams for $m=5$ at four representative values of $\kappa$, illustrating the different scenarios discussed in the previous section.
	
	\paragraph{$\kappa=0.5$.}
	At small margins, the OGP lies between the dynamical and static transitions (Fig.~\ref{fig:phaseDiagramsM5}a). Although an exponential number of metastable states of cliques already exists, the equilibrium entropy is still given by the RS solution. The RS and quenched OGP estimates therefore coincide, consistently with the fact that $m=5$ is below the saturation clique size $m_\star=14$ at this margin.
	
	\paragraph{$\kappa=0.8$.}
	The phase diagram in Fig.~\ref{fig:phaseDiagramsM5}b displays the characteristic RFOT phenomenology discussed in Sec.~\ref{sec:dynStatMain}. At sufficiently large overlaps, increasing $\alpha$ leads first to the dynamical and then to the static 1RSB transition. At smaller overlaps, the annealed solution instead becomes continuously unstable through a dAT transition.
	
	Interestingly, the OGP now lies inside the static 1RSB phase, at a large overlap $p_{\rm OGP}\simeq0.98$. The annealed approximation consequently overestimates the OGP threshold. As shown in the inset, the quenched prediction (purple star) lies on the locking line, consistently with the analytical argument of Sec.~\ref{sec:lockingMain}, and is slightly below the annealed one (red star). Although the 1RSB solution develops a Type-I instability at smaller overlaps, it remains locally stable against both types of perturbations at the OGP.
	
	\paragraph{$\kappa=1.1$.}
	A qualitatively different scenario emerges at larger margins (Fig.~\ref{fig:phaseDiagramsM5}c). In a range of overlaps that includes the OGP, the RS solution becomes continuously unstable before the static 1RSB transition is reached. Both the RS and the dynamical phases are followed by a continuous transition to a full-RSB phase.
	
	At the locked OGP point, we find $\Gamma_{\rm I}>0$ and $\Gamma_{\rm II}<0$, indicating an instability towards the aggregation of states. The numerical solution of the full-RSB equations close to the predicted OGP threshold confirms this picture, revealing a continuous hierarchy of overlaps below the locked plateau (App.~\ref{sec:fullRSBInstability}, Figs.~\ref{fig:fullRSBEntropy} and~\ref{fig:qxKappa1p1}). Interestingly, despite this qualitative change in the organization of cliques, the correction to the predicted OGP threshold appears to be very small.
	
	\paragraph{$\kappa=2.25$.}
	Perhaps surprisingly, upon further increasing the margin, the locked OGP solution becomes locally stable again (Fig.~\ref{fig:phaseDiagramsM5}d). As in the case $\kappa=0.8$, the OGP lies on the locking line within the static 1RSB phase, and both stability eigenvalues are negative.
	
	Taken together, these results suggest a non-monotonic dependence of the stability of the locked OGP solution on the margin, with an intermediate range of $\kappa$ in which further replica symmetry breaking is required. Analogous phase diagrams in the $(p,\alpha)$ plane can also be obtained in the limit $m\to\infty$. We present them for the same four values of $\kappa$ in App.~\ref{sec:largeM} (Figs.~\ref{fig:largeMphaseA} and~\ref{fig:largeMphaseB}). 
	\section{Discussion and conclusions}
	\label{sec:conclusions}
	
	We set out to understand why the annealed estimate of the OGP threshold can increase with the number of solutions, even though the threshold itself cannot. In the symmetric binary perceptron, we traced the origin of this discrepancy to the breaking of replica symmetry between cliques.
	
	Perhaps the most striking outcome of our analysis is the emergence of the clique size itself as a variational parameter. By monotonicity, one can always improve the annealed bound on the $m$-OGP threshold by taking the best bound over all clique sizes up to $m$. Remarkably, this optimization emerges naturally from the quenched computation in the symmetric binary perceptron. Through the locking mechanism, the replica symmetry breaking parameter acquires the interpretation of an effective clique size, extending the optimization to non-integer values and explaining why the predicted threshold reaches its large-$m$ limit already at finite $m$.
	
	Interestingly, locking appears to survive even in the regime where the 1RSB solution becomes unstable. Our numerical solution of the full-RSB equations at $\kappa=1.1$ and $m=5$ reveals a continuous hierarchy of overlaps below a locked upper plateau. Whether the saturation of the OGP threshold at finite clique size persists beyond the 1RSB approximation remains an open question.
	
	Other directions for future work include relaxing the assumption of permutation symmetry within cliques. Of particular interest would be the extension of our computation to the ensemble OGP involving correlated instances, which underlies rigorous obstructions to stable algorithms~\cite{gamarnik2022algorithms}.
	
	Finally, non-monotonic annealed estimates of the OGP threshold have been observed in other models as well~\cite{benedetti2025overlap,SciPostPhys.20.3.073}. This raises the question of whether locking and the emergence of an effective clique size are generic features of the geometry of multi-overlap gaps in high-dimensional random optimization problems.
	
	
	
	\appendix
	\numberwithin{equation}{section}
	\numberwithin{figure}{section}

	\section{Clique-counting monotonicity}
	\label{sec:cliqueMonotonicity}
	
	Fix a disorder realization and an overlap $p$.  Form a graph whose vertices are solutions and whose edges join pairs with overlap $p$, and let $\mathcal N_m(p)$ be its number of unlabelled $m$-cliques.  The raw counts  need not decrease with $m$: the complete graph on six vertices, for example, has $\mathcal N_2=15$ edges and $\mathcal N_3=20$ triangles. The normalized counts instead satisfy
	\begin{equation}
		\mathcal N_m(p)^{1/m}
		\geq
		\mathcal N_{m+1}(p)^{1/(m+1)}.
		\label{eq:cliqueMonotonicity}
	\end{equation}
	This follows from the Lov\'asz form of the Kruskal--Katona theorem~\cite{Frankl1984}. Indeed, if $\mathcal N_{m+1}>0$, parametrize the number of $m+1$ cliques as $\mathcal N_{m+1}=\binom{x}{m+1}$ with $x\geq m+1$.  The theorem gives $\mathcal N_m\geq\binom{x}{m}$, while\footnote{This can be shown as follows. Start from $\binom{x}{m+1} = a\,\binom{x}{m}  = a \prod_{j=1}^{m} \frac{x-j+1}{j}$ with $a = \frac{x-m}{m+1}>0$. Next notice that $\frac{x-j+1}{j}> a$ for every $j=1,\ldots, m$, therefore $a \le \binom{x}{m}^{1/m}$ and $\binom{x}{m+1} \le \binom{x}{m}^{\frac{m+1}{m}}$.} $\binom{x}{m}^{1/m}\geq\binom{x}{m+1}^{1/(m+1)}$. The case $\mathcal N_{m+1}=0$ is immediate.
	
	The partition function $\mathcal Z_m(p)$ counts ordered $m$-tuples. For different solutions, it differs from $\mathcal N_m(p)$ only by the factor $m!$, which disappears from the thermodynamic free-entropy density at fixed $m$. Therefore, the exact quenched entropies obey
	\begin{equation}
		\phi_m(p)
		=\lim_{N\to\infty}\frac{1}{mN}\mathds E\log\mathcal Z_m(p)
		\geq
		\phi_{m+1}(p).
		\label{eq:quenchedCliqueMonotonicity}
	\end{equation}
	Moreover, every $m'>m$ clique contains an $m$-clique.  Hence $m$-OGP implies
	$m'$-OGP, and $\alpha_{\rm OGP}(m)$ is non-increasing in $m$. The annealed entropy, $(mN)^{-1}\log\mathds E\mathcal Z_m$, need not satisfy this ordering because the disorder average is taken before the logarithm. A nonmonotone annealed threshold can therefore remain a valid first-moment bound, but it cannot coincide with the physical threshold. By contrast, a quenched ansatz that violates the ordering cannot represent the physical entropy.
	
	\section{Replica Computation of the \texorpdfstring{$m$}{m}-Clique Entropy}
	\label{sec:replicaComputation}
	
	In order to study the OGP, we are interested in computing the $m$-clique free entropy:
	\begin{equation}
		\phi_m=\lim_{N\to\infty}\frac1{mN}\mathds{E}\log \mathcal{Z}_m,
	\end{equation}
	where
	\begin{equation}
		\mathcal{Z}_m=\sum_{\{\boldsymbol{w}^a\}_{a=1}^m}\prod_{a=1}^m\prod_{\mu=1}^{P}\Theta\left(\varphi\left(\frac{\boldsymbol{w}^a\cdot\boldsymbol{x}^{\mu}}{\sqrt{N}}\right)\right) \,\prod_{a<b} \delta\left(p-\frac{\boldsymbol{w}^a\cdot \boldsymbol{w}^b}{N}\right).
	\end{equation}
	Here $P=\alpha N$, the configurations are $\boldsymbol w^a\in\{\pm1\}^N$, and the components of the independent patterns $\boldsymbol x^\mu$ are standard Gaussian variables.  $\varphi(\bullet)$ denotes a generic function. Unless explicitly stated, we consider $0\leq p<1$.  Throughout, $Dz=e^{-z^2/2}\,dz/\sqrt{2\pi}$ denotes the standard Gaussian measure. We will evaluate the $m$-clique free entropy by using the replica method
	\begin{equation}
		\phi_m=\lim_{N\to \infty}\lim_{n\to 0}\frac{1}{mNn}\log{\mathds{E}\mathcal{Z}_m^n}.
	\end{equation}
	In the following we will use $s, t = 1, \dots, n$ to denote replica indices, while $a, b = 1, \dots, m$ to denote clone indices. 
	
	\subsection{Disorder average}
	
	Computing the average replicated partition function gives:
	\begin{equation}
		\label{eq:ReplicatedAction}
		\mathds{E}\mathcal{Z}_m^n \propto 
		\int \dd\boldsymbol{Q}\,\dd\widehat{\boldsymbol{Q}}\,e^{mN(\mathcal{C}_m+\alpha\,\mathcal{G}_m)},
	\end{equation}
	where the entropic and energetic contributions to the replicated action read, respectively:
	\begin{subequations}
		\begin{align}
			\mathcal{C}_m=& -\frac{1}{2\,m}\sum_{s t}\sum_{ab}\widehat{Q}_{ab}^{st}\,Q_{ab}^{st}+\frac{1}{m}\log{\sum_{\{w^s_a\}} e^{\frac{1}{2}\sum_{st}\sum_{ab}\widehat{Q}_{ab}^{st}\,w^s_aw^t_b}}, \\
			\mathcal{G}_m={}&\frac{1}{m}\log\int
			\prod_{sa}\frac{dh^s_ad\hat{h}^s_a}{2\pi}\,
			\Theta\big(\varphi\left(h_a^s\right)\big) \exp\Bigg[i\sum_s\sum_a h_a^s\hat{h}_a^s
			-\frac{1}{2}\sum_{st}\sum_{ab}\hat{h}_a^s\hat{h}_b^t\,Q_{ab}^{st}\Bigg].
		\end{align}
	\end{subequations}
	where we have defined $\hat Q_{aa}^{ss} = 0$ and $Q_{ab}^{ss} = \delta_{ab} + (1-\delta_{ab})p$. For large $N$, exchanging the limits $N\to \infty$ and $n\to 0$, Eq.~\eqref{eq:ReplicatedAction} can be evaluated by steepest descent:
	\begin{equation}
		\phi_m(p)
		=
		\lim_{n \to 0}
		\frac{1}{n}
		\operatorname*{extr}_{\boldsymbol{Q}, \widehat{\boldsymbol{Q}}}
		\left\{
		\mathcal{C}_m
		+
		\alpha\,\mathcal{G}_m
		\right\}.
	\end{equation}
	Within the replica method one assumes a parametrization (or \emph{ansatz}) of the matrices $\boldsymbol{Q},\widehat{\boldsymbol{Q}}$ in terms of $n$, and then promotes $n$ to a real number to take the limit $n\to 0$. In the following we will denote by $C_m^{\rm Ansatz} = \lim\limits_{n\to 0} \frac{\mathcal{C}_m}{n}$ and $G_m^{\rm Ansatz} = \lim\limits_{n\to 0} \frac{\mathcal{G}_m}{n}$ where the superscript "Ansatz" is replaced by the label of the particular ansatz we will employ (e.g., Annealed, RS, 1RSB, \dots).

	\subsection{First Moment}
	
	The first moment (annealed) free entropy is obtained just by setting to zero all the elements of $\boldsymbol{Q},\widehat{\boldsymbol{Q}}$ except the ones imposing the constraint over the overlaps between the clones: $Q_{ab}^{st} = \delta_{st} (\delta_{ab} + (1-\delta_{ab})p)$, $\hat{Q}_{ab}^{st} = \delta_{st} (1-\delta_{ab})\, \hat{p}$
	\begin{subequations}
		\begin{align}
			\phi_m^{\text{Ann}}(p, \hat p) &= C_m^{\text{Ann}}(p,\hat{p}) + \alpha G_m^{\text{Ann}}(p)\\
			\label{eq:GSaux}
			C_m^{\text{Ann}}(p,\hat{p})&=-\frac{(m-1)}{2}p\,\hat{p}-\frac{\hat{p}}{2}+\frac{1}{m}\log{\int Dx\bigg[2\cosh{\left(\sqrt{\hat{p}} x \right)}\bigg]^m}=\\&=
			\nonumber-\frac{(m-1)}{2}p\,\hat{p}-\frac{\hat{p}}{2}+\frac{1}{m}\log{\left(\sum_{k=0}^{m}\binom{m}{k}\mathrm{e}^{\frac{\hat{p}}{2}(2k-m)^2}\right)}\,, \\
			\label{eq:energetic}
			G_m^{\text{Ann}}(p)&=\frac{1}{m}\log{\int D_{\Sigma}\boldsymbol{h}
				\, \prod_{a=1}^m\Theta(\varphi(h^a))}
			=\frac{1}{m}\log{\int Dx\,\mathcal K\left(\sqrt{p}\,x,1-p\right)^m}.
		\end{align}
	\end{subequations}
	Here $\Sigma_{ab}=\delta_{ab}+p\,(1-\delta_{ab})$ and we have defined a generic activation kernel
	\begin{equation}
		\mathcal K(\mu,\Delta)=
		\int Dz\,\Theta\left(\varphi(\mu+\sqrt{\Delta}\,z)\right).
	\end{equation}
	In particular for the symmetric binary perceptron~\cite{AubinPerkinsZdeborova2019}, where $|h|\leq \kappa$,
	\begin{equation}
		\mathcal K_{\rm SBP}(\mu,\Delta)= \frac{1}{2}\left[ \mathrm{erf}\left(\frac{\mu +\kappa}{\sqrt{2\Delta}}\right) -\mathrm{erf} \left(\frac{\mu -\kappa}{\sqrt{2\Delta}}\right) \right]
	\end{equation}
	The saddle point equation for $\hat p$ is given in the main text in equation~\eqref{eq::ph_annealed_SPE_main}.
	
	\subsubsection{The limit \texorpdfstring{$m\to\infty$}{m to infinity}} \label{app::annealed_m_large}
	For $0\leq p<1$, the kernel $\mathcal{K}$ defining the energetic term in Eq.~\eqref{eq:energetic} satisfies $0<\mathcal K<1$. Denote its maximum by $M_p$:
	\begin{equation}
		M_p=\max_{x}\mathcal{K}\left(\sqrt{p}\,x,1-p\right).
	\end{equation}
	For every $\epsilon>0$, we have
	\begin{equation}
		(M_p-\epsilon)^m\,\mathds{P}_x\left[\mathcal{K}\left(\sqrt{p}\,x,1-p\right)>M_p-\epsilon\right]\leq \int Dx\,\mathcal{K}\left(\sqrt{p}\,x,1-p\right)^{m}\leq M_p^{m}.
	\end{equation}
	The probability $\mathds{P}_x\left[\mathcal{K}\left(\sqrt{p}\,x,1-p\right)>M_p-\epsilon\right]$ is strictly positive, since the Gaussian measure has support on all the reals. Taking the $m$-th root, then the limit inferior, and finally $\epsilon\downarrow0$ gives
	\begin{equation}
		\lim_{m\rightarrow \infty}\left|\left(\int Dx\, \mathcal{K}\left(\sqrt{p}\,x,1-p\right)^m\right)^{1/m}-M_p\right|=0,
	\end{equation}
	which shows that the annealed energetic term is in this limit equal to
	\begin{equation}
		G^{\text{Ann}}_{\infty}(p)=\log{M_p}.
	\end{equation}
	Let us compute the entropic term:
	\begin{equation}
		\label{eq:EntropicPart}
		C^{\text{Ann}}_m(p,\hat p)=-\frac{m-1}{2}p\,\hat{p}-\frac{\hat{p}}{2}+\frac{1}{m}\log{\int Dx \left(2\cosh{\left(\sqrt{\hat{p}}\,x\right)}\right)^m}\,.
	\end{equation}
	In order for the entropy density to be finite, at the fixed point one should have $\hat{p}\sim u/m$, with $u$ kept finite in the limit. Therefore, one finds
	\begin{equation}
		\label{eq:EntropicPartinf}
		C^{\text{Ann}}_{\infty}(p)=\min_{u}\left\{-\frac{1}{2}p\,u+\max_{x}\left\{-\frac{x^2}{2}+\log{\left(2\cosh{\sqrt{u}}\,x\right)}\right\}\right\}\,.
	\end{equation}
	The associated fixed point equation~\eqref{eq::ph_annealed_SPE_main} becomes therefore 
	\begin{subequations}
		\label{eq::fixed_point_annealed_largem}
		\begin{align}
			p&= \tanh^2{\left(x\sqrt{u}\right)} = \frac{x\tanh{\left(x\sqrt{u}\right)}}{\sqrt{u}}\,, \\
			x&=\sqrt{u}\tanh{\left(x\sqrt{u}\right)}\,.
		\end{align}
	\end{subequations}
	The solution of the previous system gives
	\begin{equation}
		\label{eq::entropy_annealed_mlarge}
		\begin{split}
			C^{\text{Ann}}_{\infty}(p)
			&= - \frac{1+\sqrt{p}}{2} \log \left( \frac{1+\sqrt{p}}{2} \right) - \frac{1-\sqrt{p}}{2} \log \left( \frac{1-\sqrt{p}}{2} \right) = \mathcal{H}\left(\frac{1+\sqrt{p}}{2}\right)
		\end{split}
	\end{equation}
	where $\mathcal{H}(q) \equiv - q \log q - (1-q) \log(1-q)$ is the binary entropy function\footnote{A simple geometric argument allows us to why the entropy per clone is given by~\eqref{eq::entropy_annealed_mlarge} in the large $m\to\infty$ limit. Indeed we can decompose each clone as $\boldsymbol{w}^a = \overline{\boldsymbol{w}} + (\boldsymbol{w}^a - \overline{\boldsymbol{w}})$ where $\overline{\boldsymbol{w}} = \frac{1}{m} \sum_{a=1}^m \boldsymbol{w}^a$ represents the centre of mass of the clones. It easy to see that $\lVert \overline{w} \rVert^2 = \frac{1 + (m-1) p}{m} \to p$ as $m \to \infty$ and $\overline{\boldsymbol{w}} \cdot (\boldsymbol{w}^a - \overline{\boldsymbol{w}}) = 0$. 
		Therefore the fraction of clones having the $i$-th coordinate equal to $\pm 1$ is $f_i = \frac{1 \pm \sqrt{p}}{2}$}. 
	In the SBP case the maximum of $\mathcal K$ is attained at $x=0$, and the annealed free entropy for $m\to \infty $ reads:
	\begin{equation}
		\phi_{\infty}^{\text{Ann}}(p)=
		\mathcal{H}\left(\frac{1+\sqrt{p}}{2}\right) + \alpha\,\log{\operatorname{erf}\left(\frac{\kappa}{\sqrt{2\,(1-p)}}\right)}.
	\end{equation}
	Note that setting $p=0$ one recovers the exact equilibrium entropy of the SBP: $\phi_{\infty}^{\rm Ann}(p=0) = \phi_{m=1}$. We remind that the value of $\alpha$ above which there exists no solution is for the SBP given by
	\begin{equation}
		\label{eq::SAT/UNSAT}
		\alpha_{\rm SAT}(\kappa) = - \frac{\log2}{\log \mathrm{erf}\left( \frac{\kappa}{\sqrt{2}} \right)} \,.
	\end{equation}

	\subsection{Replica-Symmetric Ansatz}
	\label{sec:replicaSymmetricAppendix}
	
	At fixed overlap $p$ within each clique, replica symmetry makes every pair of distinct cliques equivalent. Keeping the permutation symmetry of the $m$ members of each clique, we therefore write
	\begin{equation}
		Q^{st}_{ab}=q_0,\qquad \widehat Q^{st}_{ab}=\hat q_0
		\qquad (s\ne t,\; a,b=1,\ldots,m).
	\end{equation}
	The same-clique blocks retain $Q^{ss}_{ab}=\delta_{ab}+(1-\delta_{ab})p$ and $\widehat Q^{ss}_{ab}=(1-\delta_{ab})\hat p$. To evaluate Eq.~\eqref{eq:ReplicatedAction}, we condition on the Gaussian field shared by all cliques and integrate over the field specific to one clique. At a given shared field $h$, the resulting spin and constraint factors are
	\begin{align}
		Z_S(h)&=\int Dt\,\bigl[2\cosh(h+\sqrt{\hat p-\hat q_0}\,t)\bigr]^m,\\
		Z_E(h)&=\int Dt\,\mathcal K(h+\sqrt{p-q_0}\,t,1-p)^m .
	\end{align}
	For either factor, the $n$ cliques give $Z(h)^n$ at fixed $h$. Taking $n\to0$ thus gives an average of $\log Z(h)$ over the shared field. The RS free entropy per clone is 
	\begin{align}
		\phi_m^{\rm RS}
		={}&-\frac{1+(m-1)p}{2}\,\hat p+\frac{m}{2}\,q_0\hat q_0
		\nonumber\\
		&+\frac{1}{m}\int Dz\,\log Z_S(\sqrt{\hat q_0}\,z)
		+\frac{\alpha}{m}\int Dz\,\log Z_E(\sqrt{q_0}\,z).
		\label{eq:cliqueRSAction}
	\end{align}
	At fixed $p$ we extremize over $\hat p$, $q_0$ and $\hat q_0$. Gaussian integration by parts gives the two inter-clique saddle equations
	\begin{align}
		q_0&=\frac{1}{m^2}\int Dz\,
		\bigl[(\log Z_S)'(\sqrt{\hat q_0}\,z)\bigr]^2,\\
		\hat q_0&=\frac{\alpha}{m^2}\int Dz\,
		\bigl[(\log Z_E)'(\sqrt{q_0}\,z)\bigr]^2 ,
	\end{align}
	where a prime denotes a derivative with respect to $h$.
	
	For the symmetric binary perceptron, reversing all $m$ configurations of one clique preserves its internal overlaps and every constraint, while reversing the sign of its overlaps with the other cliques. On the RS branch that preserves this symmetry, $q_0=0$. The saddle equations make this branch explicit. Both $Z_S(h)$ and $Z_E(h)$ are even in $h$, the latter because $\mathcal K(\mu,1-p)$ is even in $\mu$. Their first derivatives vanish at the origin, so $q_0=\hat q_0=0$ solves both equations. The shared fields then vanish, and the replicated action factorizes over cliques. Equations~\eqref{eq:GSaux} and~\eqref{eq:energetic} give
	\begin{equation}
		\phi_m^{\rm RS}(p)
		=\operatorname*{extr}_{\hat p}
		\bigl[C_m^{\rm Ann}(p,\hat p)+\alpha G_m^{\rm Ann}(p)\bigr]
		=\phi_m^{\rm Ann}(p).
	\end{equation}
	This saddle gives the quenched prediction while it is the equilibrium saddle. Equation~\eqref{eq:fullRSBRSCriterion} tests its local stability. To allow a discontinuous transition while the RS saddle is still locally stable, we next distinguish the overlaps of cliques within and between groups.

	\subsection{One-Step RSB Ansatz}
	\label{sec:symmetric1RSB}
	
	We now introduce a one-step RSB ansatz (1RSB) in the space of replicated $m$-cliques, keeping the $m$ solutions inside each clique equivalent. At the one-step level, we divide the $n$ cliques in $n/\theta$ groups containing $\theta$ cliques each. We use the unnormalized breaking parameter $y$, with
	\begin{equation}
		0<y\leq m,\qquad \theta=\frac{y}{m}\in(0,1].
	\end{equation}
	The covariance matrix between solutions can be written as follows
	\begin{equation}
		\boldsymbol{Q}=\mathds{1}_{n\,m/y}\otimes\mathds{1}_{y/m}\otimes D_d+\mathds{1}_{n\,m/y}\otimes J_{y/m}\otimes D_1+J_{n\,m/y}\otimes\bigl(\mathds{1}_{y/m}+J_{y/m}\bigr)\otimes D_0,
	\end{equation}
	where $\mathds 1_r$ is the $r\times r$ identity matrix and $J_r$ has zero diagonal and unit off-diagonal entries.  Replica block sizes are continued analytically after the matrix algebra is performed. The clique-space blocks are
	\begin{equation}
		(D_d)_{ab}=\delta_{ab}+p\,(1-\delta_{ab}),\qquad (D_1)_{ab}=q_1,\qquad (D_0)_{ab}=q_0.
	\end{equation}
	The order parameters $q_1$ and $q_0$ denote, respectively, the overlap between solutions in cliques within the same one-step block and in cliques belonging to different blocks.
	
	Note that, since the clique already contains the fixed internal level $p$, the one-step ansatz for replicated cliques has the same nested Gaussian structure as a standard two-step RSB computation: two inter-clique levels $q_0,q_1$ below the fixed intra-clique level $p$.
	
	The corresponding conjugate matrix reads
	\begin{equation}
		\widehat{\boldsymbol{Q}}=\mathds{1}_{n\,m/y}\otimes\mathds{1}_{y/m}\otimes \widehat{D}_d+\mathds{1}_{n\,m/y}\otimes J_{y/m}\otimes \widehat{D}_1+J_{n\,m/y}\otimes\bigl(\mathds{1}_{y/m}+J_{y/m}\bigr)\otimes \widehat{D}_0,
	\end{equation}
	where
	\begin{equation}
		(\widehat{D}_d)_{ab}=(1-\delta_{ab}) \hat p,\qquad (\widehat{D}_1)_{ab}=\hat q_1,\qquad (\widehat{D}_0)_{ab}=\hat q_0.
	\end{equation}
	The 1RSB free entropy is
	\begin{subequations}
		\begin{align}
			\phi_m^{\rm 1RSB}
			&=C_m^{\rm 1RSB}+\alpha\, G_m^{\rm 1RSB} \,,\\
			\label{eq:sym1RSBGsGeneral} C_m^{\rm 1RSB} &=
			-\frac{m-1}{2}p\,\hat p-\frac{1}{2}\hat p
			+\frac{m-y}{2}q_1\hat q_1+\frac{y}{2}q_0\hat q_0+\frac{1}{y}\int Dx_0\,
			\log\int Dx_1\,Z_S(x_0,x_1)^{y/m}\,, \\
			G_m^{\rm 1RSB}
			&=\frac{1}{y}\int Dx_0\,
			\log\int Dx_1\,Z_E(x_0,x_1)^{y/m}.
			\label{eq:sym1RSBGeGeneral}
		\end{align}
	\end{subequations}
	where we have defined the following quantities
	\begin{subequations}
		\begin{align}
			Z_S(x_0,x_1) &=
			\int Dt\,\left[2\cosh{\left(\sqrt{\hat p-\hat q_1}\,t
				+\sqrt{\hat q_1-\hat q_0}\,x_1
				+\sqrt{\hat q_0}\,x_0\right)}\right]^m,
			\label{eq:sym1RSBZSgeneral} \\
			Z_E(x_0,x_1) &=
			\int Dt\,\mathcal K\left(\sqrt{q_0}\,x_0
			+\sqrt{q_1-q_0}\,x_1
			+\sqrt{p-q_1}\,t,1-p\right)^m.
			\label{eq:sym1RSBZEgeneral}
		\end{align}
	\end{subequations}
	Note that the elements of the overlap matrices $\boldsymbol{Q}$ and $\widehat{\boldsymbol{Q}}$ satisfy the following inequalities
	\begin{equation}
		0\leq q_0\leq q_1\leq p,
		\qquad
		0\leq \hat q_0\leq \hat q_1\leq \hat p,
	\end{equation}
	
	\subsubsection{Entropy and saddle point equations in the $q_0 = \hat q_0 = 0$ ansatz}
	\label{sec:sym1RSBZeroBackground}
	
	For symmetric activations, and in particular for the symmetric binary perceptron, the subspace
	\begin{equation}
		q_0=\hat q_0=0
	\end{equation}
	is self-consistent and one can check that any solution having $q_0$, $\hat q_0 \ne 0$ is non-physical by symmetry reasons. We therefore restrict in the following the discussion to this case; for simplicity we will relabel the quantities
	\begin{equation}
		q\equiv q_1,\qquad \hat q\equiv \hat q_1.
	\end{equation}
	The relevant fields reduce to
	\begin{equation}
		H_S(t,x)=\sqrt{\hat p-\hat q}\,t+\sqrt{\hat q}\,x,
		\qquad
		H_E(v,x)=\sqrt{p-q}\,v + \sqrt q\,x,
		\label{eq:sym1RSBFieldsZero}
	\end{equation}
	and
	\begin{equation}
		Z_S(x)=
		\int Dt\,\left[2\cosh H_S(t,x)\right]^m,
		\qquad
		Z_E(x)=
		\int Dv\,\mathcal K\left(H_E(v, x),1-p\right)^m.
		\label{eq:sym1RSBZEzero}
	\end{equation}
	The one-step RSB entropic and energetic terms therefore simplify as
	\begin{subequations}
		\label{eq::free_entropy_1RSB_q0=0}
		\begin{align}
			\phi_m^{\rm 1RSB}
			&=C_m^{\rm 1RSB}+\alpha\, G_m^{\rm 1RSB} \,,\\
			\label{eq:sym1RSBGsZero} C^{\rm 1RSB}_m
			&=
			-\frac{1+(m-1) p}{2}\hat p
			+\frac{m-y}{2}q\hat q
			+\frac{1}{y}\log\int Dx\,Z_S(x)^{y/m} \,, \\
			\label{eq:sym1RSBGeZero} G^{\rm 1RSB}_m
			&=\frac{1}{y}\log\int Dx\,Z_E(x)^{y/m}.
		\end{align}
	\end{subequations}
	At fixed $p$, the variational parameters are $\hat p,q,\hat q$ and $y$. Introduce the tilted averages
	\begin{equation}
		\langle A\rangle_S=
		\frac{\int Dx\,Z_S(x)^{y/m}A(x)}
		{\int Dx\,Z_S(x)^{y/m}},
		\qquad
		\langle A\rangle_E=
		\frac{\int Dx\,Z_E(x)^{y/m}A(x)}
		{\int Dx\,Z_E(x)^{y/m}}.
		\label{eq:sym1RSBTiltedAverages}
	\end{equation}
	At fixed $x$ define the quantities
	\begin{subequations}
		\label{eq::def_ms_cs}
		\begin{align}
			\label{eq:sym1RSBmS}
			m_S(x)&= \frac{\int Dt\,\tanh H_S(t,x)\,[2\cosh H_S(t,x)]^m}{Z_S(x)} \,,\\
			c_S(x)&= \frac{\int Dt\,\tanh^2 H_S(t,x)\,[2\cosh H_S(t,x)]^m} {Z_S(x)} \,.
			\label{eq:sym1RSBcS}
		\end{align}
	\end{subequations}
	For the energetic part, let
	\begin{equation}
		\ell(\mu,\Delta)=\partial_\mu\log\mathcal K(\mu,\Delta),
		\label{eq:sym1RSBell}
	\end{equation}
	and
	\begin{subequations}
		\label{eq::def_me_ce}
		\begin{align}
			m_E(x) &= \frac{\int Dv\,\ell(H_E(v, x),1-p)\, \mathcal K(H_E(v, x),1-p)^m}{Z_E(x)} \,,
			\label{eq:sym1RSBrhoE} \\
			c_E(x) &=  \frac{\int Dv\,\ell^2(H_E(v, x),1-p)\, \mathcal K(H_E(v, x),1-p)^m}{Z_E(x)} \,.
			\label{eq:sym1RSBcE}
		\end{align}
	\end{subequations}
	Taking derivatives of the free energy with respect to $\hat p,q,\hat q$ and using integration by parts, it is easy to show that one gets the saddle point equations
	\begin{subequations}
		\label{eq::SPE_1RSB_before}
		\begin{align}
			\partial_{\hat p} \phi_m^{\rm 1RSB} &= \frac{1-m}{2} \left[ p - \langle c_S(x)\rangle_S \right] = 0 \,,  \\ 
			\label{eq::Derqhat_phi1RSB}
			\partial_{\hat q} \phi_m^{\rm 1RSB} &= \frac{m-y}{2} \left[ q- \langle m_S(x)^2\rangle_S \right] = 0 \,, \\ 
			\partial_{q} \phi_m^{\rm 1RSB} &= \frac{m-y}{2} \left[ \hat q - \alpha\,\langle m_E(x)^2\rangle_E \right] = 0 \,,
			\label{eq::Derq_phi1RSB}
		\end{align}
	\end{subequations}
	which give, assuming $m \ne 1$ and $y \ne m$
	\begin{subequations}
		\label{eq::SPE_1RSB}
		\begin{align}
			p&=\langle c_S(x)\rangle_S \,, \label{eq:sym1RSBpEq} \\ 
			q&=\langle m_S(x)^2\rangle_S\,, \label{eq:sym1RSBqEq} \\ 
			\hat q &=\alpha\,\langle m_E(x)^2\rangle_E.
			\label{eq:sym1RSBhatqEq}
		\end{align}
	\end{subequations}
	Notice that for the SBP the annealed saddle point $q=\hat q = 0$ is always a solution to the previous equations. 
	Similarly, if we also optimize over $y$ we get the additional saddle point equation
	\begin{equation}
		\begin{split}
			0={}&
			-\frac{q\hat q}{2}
			-\frac{1}{y^2}\log\int Dx\,Z_S(x)^{y/m}
			+\frac{1}{my}\langle\log Z_S(x)\rangle_S\\
			&+\alpha\left[
			-\frac{1}{y^2}\log\int Dx\,Z_E(x)^{y/m}
			+\frac{1}{my}\langle\log Z_E(x)\rangle_E
			\right].
		\end{split}
		\label{eq:sym1RSByEq}
	\end{equation}

	\subsubsection{Expansion around \texorpdfstring{$y=m$}{y=m}} \label{sec::static_dynamic_expansion}
	
	In order to find the emergence of a truly 1RSB phase in the case of the clones system it is necessary to expand the 1RSB free energy around $y=m$, which corresponds to $\theta=1$. We point out that similar expansions have been done in the cases of uncloned systems in several spin glass models, such as the spherical $p$-spin model~\cite{DeSantis1995,Monasson1995,FerrariLeuzzi2012}.  At first order in $m-y$, the two Gaussian levels recombine:
	\begin{equation}
		\sqrt{\hat p-\hat q}\,t+\sqrt{\hat q}\,x
		\sim \mathcal N(0,\hat p),
		\qquad
		\sqrt q\,x+\sqrt{p-q}\,v
		\sim \mathcal N(0,p).
	\end{equation}
	Therefore the $y=m$ free entropy is the annealed $m$-clique free entropy,
	\begin{equation}
		\phi_m^{\rm 1RSB}(y=m)=
		C_m^{\rm Ann}(p,\hat p)+\alpha G_m^{\rm Ann}(p)
		=\phi_m^{\rm Ann}(p),
	\end{equation}
	where $\hat p$ is evaluated at its annealed saddle. 
	Next, set
	\begin{equation}
		y=m-\epsilon,\qquad 0<\epsilon\ll1.
	\end{equation}
	We write
	\begin{equation}
		\phi_m^{\rm 1RSB}(m-\epsilon)
		=\phi_m^{\rm Ann}(p, \hat p)
		+\epsilon\,\Psi(p,q,\hat p,\hat q;\alpha)
		+O(\epsilon^2).
		\label{eq:psiExpansion}
	\end{equation}
	with $\Psi = - \left. \frac{\partial \phi_m^{\rm 1RSB}}{\partial y} \right|_{y=m}$. Note that $\Sigma = y^2 \Psi$ is the usual \emph{complexity} defined in spin glass theory~\cite{monasson1999determining}. Define
	\begin{equation}
		I_S=\int Dx\,Z_S(x),
		\qquad
		I_E=\int Dx\,Z_E(x),
	\end{equation}
	and the $y=m$ tilted measures
	\begin{equation}
		dP_S(x)=\frac{Dx\,Z_S(x)}{I_S},
		\qquad
		dP_E(x)=\frac{Dx\,Z_E(x)}{I_E}.
	\end{equation}
	Then
	\begin{equation}
		\Psi(p,q,\hat p,\hat q;\alpha)
		=\Psi_S(p,q,\hat p,\hat q)
		+\alpha\,\Psi_E(p,q) \,,
	\end{equation}
	with
	\begin{subequations}
		\begin{align}
			\Psi_S &= \frac{1}{2}q\hat q
			+\frac{1}{m^2}
			\left[
			\log I_S-\int dP_S(x)\,\log Z_S(x)
			\right] \,,
			\label{eq:psiS} \\
			\Psi_E &=\frac{1}{m^2}
			\left[
			\log I_E-\int dP_E(x)\,\log Z_E(x) \right]\,. \label{eq:psiE}
		\end{align}
	\end{subequations}
	Equivalently,
	\begin{equation}
		\Psi
		=\frac{1}{2}q\hat q
		-\frac{1}{m^2}\int dP_S(x)\log\frac{Z_S(x)}{I_S}
		-\frac{\alpha}{m^2}\int dP_E(x)\log\frac{Z_E(x)}{I_E}.
	\end{equation}
	For fixed $p$ and $q$, we have to optimize with respect to $\hat p$ and $\hat q$ only. The saddle point equation for $\hat p$ is given by the annealed saddle point equation~\eqref{eq::ph_annealed_SPE_main}. The equation for $\hat q$ is obtained by differentiating $\Psi_S$ in~\eqref{eq:psiS} and one gets therefore the system of equations
	\begin{subequations}
		\begin{align}
			p&=\int dP_S(x)\,c_S(x) = \frac{\displaystyle\int Dx\,\left[2\cosh\left(\sqrt{\hat p}\,x\right)\right]^m
				\tanh^2\left(\sqrt{\hat p}\,x\right)}
			{\displaystyle\int Dx\,\left[2\cosh\left(\sqrt{\hat p}\,x\right)\right]^m} \,,\\
			q&=\int dP_S(x)\,m_S(x)^2\,.
		\end{align}
		\label{eq:endpointEntropicEquations}
	\end{subequations}
	Notice that those equations are exactly equal to respectively~\eqref{eq:sym1RSBpEq} and~\eqref{eq:sym1RSBqEq} in the limit $y \to m$. Indeed the equation for $\hat q$ can be simply obtained by differentiating with respect to $y$ the saddle point equation~\eqref{eq::Derqhat_phi1RSB} and then setting $y=m$, as derivatives commute. 
	Thus one may view $\Psi_S$ and $\Psi_E$ as functions of $p$ and $q$ after solving \eqref{eq:endpointEntropicEquations}. In the following we will therefore define the function $\Psi_p(q;\alpha)$ as
	\begin{equation}
		\Psi_p(q;\alpha)
		=\Psi_S(p,q)+\alpha\,\Psi_E(p,q),
		\qquad 0\leq q\leq p,
	\end{equation}
	The dynamical and static transitions obtained from $\Psi_p$ are defined in Sec.~\ref{sec:dynStatMain}, Eqs.~\eqref{eq:alphaDynMain} and~\eqref{eq:alphaStatMain} and can be equivalently expressed as
	\begin{subequations}
		\begin{align}
			\alpha_{\rm dyn}(p) &= \inf_{0<q\leq p}\left[-\frac{\partial_q\Psi_S(p,q)}{\partial_q\Psi_E(p,q)}\right] \,,\\ 
			\alpha_{\rm stat}(p)&=\min_{0<q\leq p}\left[-\frac{\Psi_S(p,q)}{\Psi_E(p,q)}\right] \,.
		\end{align}
	\end{subequations}
	Eqs.~\eqref{eq:alphaDynMain} and~\eqref{eq:alphaStatMain} assume that $q_{\rm dyn}$ and $q_{\rm stat}$ lie strictly between $0$ and $p$. If instead the non-trivial stationary point emerges continuously from $q=0$, the dynamical transition coincides with the dAT instability of the annealed solution~\cite{deAlmeidaThouless1978}. If it emerges at $q=p$, the solution is locked, see next section. 
	
	\subsubsection{The locking line}
	\label{sec:1RSBLocking}
	
	In certain cases, starting from a 1RSB solution and increasing $p$, one can find out that for a value of $p<1$ the value of $q$ tends to $p$. We call \emph{locking}, the line in the $(\alpha, p)$ plane for which $q=p$. Consequently one also finds $\hat q=\hat p$. We show here how to compute this line. The locking entropy is obtained by performing the limit $q \to p$ of $\phi_m^{\rm 1RSB}$ in~\eqref{eq::free_entropy_1RSB_q0=0} which give
	\begin{subequations}
		\begin{align}
			\phi_{\rm lock} &= \lim\limits_{q\to p} \phi_m^{\rm 1RSB} = C_{\rm lock}(p,\hat p,y) + \alpha G_{\rm lock}(p,y)\\
			C_{\rm lock}(p,\hat p,y) 
			&=-\frac{1+(y-1)p}{2}\,\hat p
			+\frac{1}{y}\log\int Dx\,\left[2\cosh\left(\sqrt{\hat p}\,x\right)\right]^y,\\
			G_{\rm lock}(p,y)
			&=\frac{1}{y}\log\int Dx\,\mathcal K\left(\sqrt p\,x,1-p\right)^y \,.
		\end{align}
		\label{eq:1RSBBoundaryFreeEntropy}
	\end{subequations}
	Notice that $m$ has disappeared from the locked action; it survives only
	through the admissible range 
	\begin{equation}
		0< y \le m
	\end{equation}
	Note also that for $y=m$ the locked free entropy reduces to the annealed one~\eqref{eq:GSaux}. 
	The saddle point for $\hat p$ in the $q \to p$ can be obtained from Eq.~\eqref{eq:sym1RSBpEq} and gives
	\begin{equation}
		p=
		\frac{\displaystyle\int Dx\,\left[2\cosh\left(\sqrt{\hat p}\,x\right)\right]^y
			\tanh^2\left(\sqrt{\hat p}\,x\right)}
		{\displaystyle\int Dx\,\left[2\cosh\left(\sqrt{\hat p}\,x\right)\right]^y}.
		\label{eq:1RSBBoundaryEntropicSaddle}
	\end{equation}
	A similar conclusion can be drawn for the equation for $y$:
	\begin{equation}
		\label{eq::dery_phi_lock}
		\partial_y \phi_{\rm lock} = 0
	\end{equation}
	Approaching the upper boundary from $q<p$, Eq.~\eqref{eq::Derq_phi1RSB} gives the left $q$ derivative
	\begin{equation}
		\left.\lim_{q\uparrow p}\partial_q\phi_m^{\rm 1RSB}\right|_{\hat q=\hat p}
		=\frac{m-y}{2}\left(\hat p-\alpha R_{\rm lock}\right).
		\label{eq:1RSBLeftBoundaryDerivative}
	\end{equation}
	where
	\begin{equation}
		R_{\rm lock}(p,y)=
		\frac{\displaystyle\int Dx\,\mathcal K\left(\sqrt p\,x,1-p\right)^y\,
			\ell\left(\sqrt p\,x,1-p\right)^2}
		{\displaystyle\int Dx\,\mathcal K\left(\sqrt p\,x,1-p\right)^y}.
		\label{eq:1RSBBoundaryResponse}
	\end{equation}
	For $0<y<m$, the 1RSB solution first reaches the locked line when this derivative vanishes, or equivalently, when the equation \eqref{eq:sym1RSBhatqEq} first becomes compatible with $q=p$ and $\hat q=\hat p$.  The locking condition is therefore
	\begin{equation}
		\alpha_{\rm lock} = \frac{\hat p}{R_{\rm lock}(p,y)}.
		\label{eq:1RSBLockingCondition}
	\end{equation}
	The locking line can therefore be obtained by solving the coupled equations~\eqref{eq:1RSBBoundaryEntropicSaddle},~\eqref{eq::dery_phi_lock} and~\eqref{eq:1RSBBoundaryResponse} for $\hat p$, $y$ and $\alpha_{\rm lock}$. The locking line may intersect the static line, see e.g. Fig.~\ref{fig:phaseDiagramsM5}(b) and (d) in the main text. In the point of intersection one has $y \to m$. For a fixed value of $m$ the locking line is nonphysical if the saddle point gives $y > m$. For example in the case $m=5$, $\kappa = 0.5$ in Fig.~\ref{fig:phaseDiagramsM5}(a) it happens that the locking line is either above the SAT/UNSAT transition or it has $y>m$.

	\subsubsection{Locked OGP transition} \label{app::lockedOGP}
	
	In this section we compute the OGP transition using a locked 1RSB ansatz. This means that we have to impose the following additional conditions
	\begin{equation}
		\label{eq::OGP_locking_conditions}
		\phi_{\rm lock}=0, \qquad \frac{d\phi_{\rm lock}}{dp}=0 \,.
	\end{equation}
	For fixed $y$ and $\kappa$, let $\hat p_y(p)$ denote the
	relevant solution of the entropic saddle point equation in~\eqref{eq:1RSBBoundaryEntropicSaddle}.  The value of $\alpha$ at which the locked free entropy vanishes is
	\begin{equation}
		\alpha_0(p,y;\kappa)
		=-\frac{C_{\rm lock}\bigl(p,\hat p_y(p),y\bigr)}{G_{\rm lock
			}(p,y)},
		\label{eq:1RSBLockedAlphaAtP}
	\end{equation}
	where the dependence of $G_{\rm lock}$ on $\kappa$ through $\mathcal K$ is left implicit. Imposing also the second OGP condition~\eqref{eq::OGP_locking_conditions}, we therefore define the fixed-$y$ locked threshold as
	\begin{equation}
		A_\kappa(y)
		=\min_{0\leq p<1}\alpha_0(p,y;\kappa) \,.
		\label{eq:1RSBLockedThresholdAtY}
	\end{equation}
	For the symmetric binary perceptron, the $p=0$ candidate is the ordinary SAT/UNSAT threshold of~\eqref{eq::SAT/UNSAT}. A non-trivial OGP transition therefore requires a minimizing solution with $p>0$ and $A_\kappa(y)<\alpha_{\rm SAT}(\kappa)$. Using $\phi_{\rm lock}=0$ and the envelope theorem for the $\hat p$ saddle point gives
	\begin{equation}
		\frac{d\alpha_0}{dp}
		=-\frac{1}{G_{\rm lock}}\left(\frac{dC_{\rm lock}}{dp}
		+\alpha_0\frac{dG_{\rm lock}}{dp}\right)
		=-\frac{y-1}{2G_{\rm lock}}\left(\alpha_0R_{\rm lock}-\hat p_y(p)\right).
		\label{eq:1RSBLockedAlphaDerivative}
	\end{equation}
	Consequently, $d\alpha_0/dp=0$ at a non-trivial interior minimum is
	equivalent to the locking condition of Eq.~\eqref{eq:1RSBLockingCondition}\footnote{This can be shown equivalently by computing the derivative of the locking free entropy 
		\begin{equation}
			\frac{d\phi_{\rm lock}}{dp} =\frac{y-1}{2}\left(\alpha R_{\rm lock}-\hat p\right).
			\label{eq:1RSBBoundaryDerivative}
		\end{equation}
		where we have used integration by parts and the fact that the kernel $\mathcal K(\mu,\Delta)$ obeys the heat equation $\partial_\Delta\mathcal K=\frac12\partial_\mu^2\mathcal K$. Combining this result with Eq.~\eqref{eq:1RSBLeftBoundaryDerivative}, for $0<y<m$ one obtains
		\begin{equation}
			\frac{d\phi_b}{dp}
			=-\frac{y-1}{m-y}
			\left.\partial_q^-\phi_m^{\rm 1RSB}\right|_{q=p,\,\hat q=\hat p}.
			\label{eq:1RSBLockingDerivativeIdentity}
		\end{equation}
		Thus, for $0<p<1$, $0<y<m$, and $y\neq1$, the locking condition \eqref{eq:1RSBLockingCondition} automatically forces the second of the OGP conditions~\eqref{eq::OGP_locking_conditions}}. This reduces the fixed-$y$ OGP calculation to the one-dimensional minimization in Eq.~\eqref{eq:1RSBLockedThresholdAtY}. This already tells us that a (local) minimum of the zero 1RSB entropy line is always found on the locking line. 
	
	The parent clique size $m$ does not appear explicitly in the locked action and
	enters only through the admissible range $0<y\leq m$.  Restoring this constraint gives the one-step locked OGP prediction
	\begin{equation}
		\alpha_{\rm OGP}^{\rm lock}(m,\kappa)
		=\min_{0<y\leq m}A_\kappa(y).
		\label{eq:1RSBLockedParentEnvelope}
	\end{equation}
	Since increasing $m$ enlarges the minimization domain, this expression is
	non-increasing in the parent clique size.  If the global minimum of
	$A_\kappa(y)$ is attained at finite $y$, let $y_\star(\kappa)$ be its smallest
	minimizer.  The constraint
	$y\leq m$ is then inactive for every $m\geq y_\star(\kappa)$, and
	\begin{equation}
		\alpha_{\rm OGP}^{\rm lock}(m,\kappa)
		=A_\kappa\bigl(y_\star(\kappa)\bigr),
		\qquad m\geq y_\star(\kappa).
		\label{eq:1RSBLockedPlateau}
	\end{equation}
	Thus, for integer clique sizes, the plateau begins at
	$m=\lceil y_\star(\kappa)\rceil$.  If the infimum is reached only as
	$y\to\infty$, no finite-$m$ plateau follows from this argument.
	
	Summarizing, the locked OGP threshold is therefore characterized by solving the following system of equations for $p, y, \hat p, \alpha_{\rm OGP}^{\rm lock}$
	\begin{equation}
		\phi_{\rm lock}=0,
		\qquad
		\partial_y\phi_{\rm lock}=0,
		\qquad
		\partial_{\hat p}\phi_{\rm lock}=0,
		\qquad
		\alpha_{\rm OGP}^{\rm lock} \, R_{\rm lock}-\hat p=0,
		\label{eq:1RSBBoundaryOGPSystem}
	\end{equation}
	together with $0<p<1$, $0<y<m$.  In other words, the boundary OGP is the intersection of the locking line with the optimized $\phi_{\rm lock}=0$.

	\begin{figure}[t]
		\centering
		\safeincludegraphics[width=0.98\textwidth]{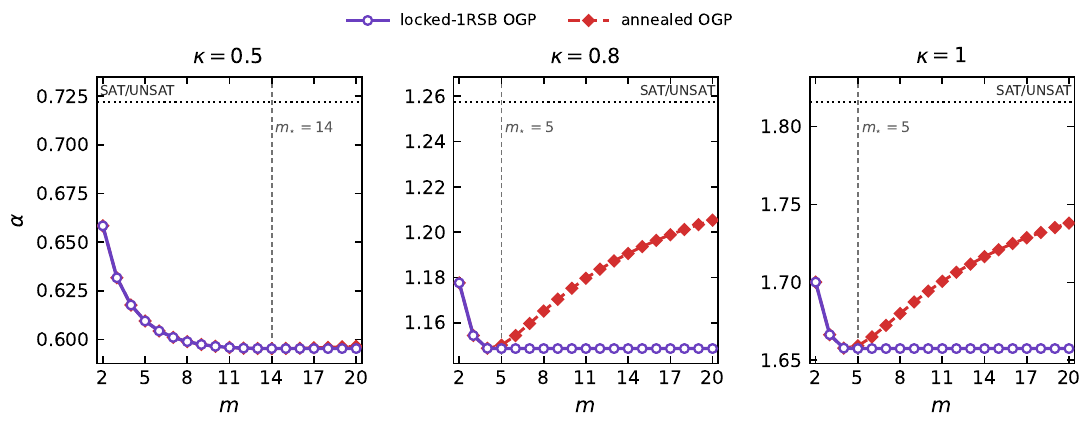}
		\caption{OGP estimates as a function of the clique size $m$ for
			$\kappa=0.5$, $0.8$, and $1$.  Purple circles show the locked-1RSB
			prediction given by Eq.~\eqref{eq:1RSBLockedParentEnvelope}, red diamonds show
			the annealed estimate, and the black dotted lines are the corresponding
			SAT/UNSAT thresholds.  The vertical dashed lines mark
			$m_\star=\lceil y_\star\rceil$, with $m_\star=14$, $5$, and $5$ from
			left to right.  At smaller $m$ the two estimates coincide because the
			minimizer is attained at the boundary of the domain of definition of $y$, i.e. $y=m$; once $y_\star<m$, the locked-1RSB prediction stabilizes while the
			annealed estimate turns upward.}
		\label{fig:sm-alpha-ogp-vs-m}
	\end{figure}
	
	Figure~\ref{fig:sm-alpha-ogp-vs-m} illustrates this parent-size dependence for three representative margins.  The OGP transition computed within the 1-step locked RSB ansatz obeys the required monotonicity in $m$ and becomes constant once the finite optimizer $y_\star(\kappa)$ is accessible.  Before that point the minimizer is pinned to the endpoint $y=m$, where the locked 1RSB ansatz coincides with the annealed/RS estimate. The latter turns upward at larger $m$ and therefore does not satisfy the exact clique-counting monotonicity.


	\subsubsection{$p\to 1$ limit of the dynamical and static lines} 
	\label{sec:alphaDynHighOverlap}
	
	The limit $p\to1$ collapses the $m$-clique into a single
	configuration.  We now show directly that, for every $\alpha, \kappa >0$ the dynamical transition vanishes. Recall that the dynamical transition is computed by expanding the 1RSB free entropy around $y=m$. The derivative of $\Psi_p$ entering the dynamical transition (Sec.~\ref{sec:dynStatMain}) can be written as
	\begin{equation}
		\partial_q\Psi_p(q;\alpha)
		=\frac{1}{2}\left[\hat q-\alpha R_E(p,q)\right],
		\qquad
		R_E(p,q):=\left\langle m_E(x)^2\right\rangle_E.
		\label{eq:alphaDynEndpointDerivative}
	\end{equation}
	Reminding that the dynamical transition is given by~\eqref{eq:alphaDynMain}, the particular case $q=p$ provides an upper bound
	\begin{equation}
		0\leq\alpha_{\rm dyn}(p)
		\leq\lim_{q\uparrow p}\frac{\hat q}{R_E(p,q)}
		=\frac{\hat p_m(p)}{R_{\rm lock}(p,m)}.
		\label{eq:alphaDynEndpointBound}
	\end{equation}
	where $\hat p_m(p)$ is the solution to~\eqref{eq:1RSBBoundaryEntropicSaddle} with $y=m$ and we remind that $R_{\rm lock}$ is given in~\eqref{eq:1RSBBoundaryResponse}. We will now evaluate the right hand side in the limit $p \to 1$. It is clear from equation~\eqref{eq:1RSBBoundaryEntropicSaddle} that when $p \to 1$, $\hat p \to \infty$. Setting $\delta=1-p$, we have
	\begin{equation}
		\label{eq::eq_delta}
		\delta = 4 \frac{\int Dx \, \left[2\cosh\left(\sqrt{\hat p}\,x\right)\right]^{m-2}}{\int Dx \, \left[2\cosh\left(\sqrt{\hat p}\,x\right)\right]^m} \equiv 4 \frac{I_{m-2}(\hat p)}{I_m(\hat p)} \,.
	\end{equation}
	The function $I_r(\hat p)$ can be written in the large $\hat p$ limit as

	\begin{equation}
		I_r(\hat p)
		=\sum_{k=0}^{r}\binom{r}{k}
		e^{\frac{\hat p}{2}(r-2k)^2}
		\underset{\hat p\to\infty}{\sim}
		\begin{cases}
			1, & r=0,\\[2pt]
			2e^{r^2\hat p/2}, & r\ge1,
		\end{cases}
	\end{equation}
	which substituted into~\eqref{eq::eq_delta} gives
	\begin{equation}
		\delta\sim
		\begin{cases}
			2e^{-2\hat p}, & m=2,\\[2pt]
			4e^{-2(m-1)\hat p}, & m\ge3.
		\end{cases}
	\end{equation}
	i.e.\
	\begin{equation}
		\hat p_m(p)
		=\frac{1}{2(m-1)}\log\frac{1}{\delta}+O_m(1).
		\label{eq:alphaDynEntropicHighOverlap}
	\end{equation}
	Concerning $R_{\rm lock}$, it is easy to see that $\mathcal K(\mu,\delta)$ changes on a scale
	$\sqrt\delta$ around each decision boundary, which in the SBP means $\mu=\pm\kappa$. In the limit $\delta \to 0$, $\mathcal K(\mu,\delta) \to \Theta(\kappa - |\mu|)$ and therefore
	$\partial_\mu\log\mathcal K=O(\delta^{-1/2})$ in a layer 
	of width $O(\sqrt\delta)$ near the decision boundary.  Equation~\eqref{eq:1RSBBoundaryResponse} therefore gives
	\begin{equation}
		R_{\rm lock}(p,m)
		=\frac{C_{m,\kappa}}{\sqrt\delta}\,[1+o(1)],
		\qquad C_{m,\kappa}>0.
		\label{eq:alphaDynEnergeticHighOverlap}
	\end{equation}
	Combining Eqs.~\eqref{eq:alphaDynEntropicHighOverlap} with
	\eqref{eq:alphaDynEnergeticHighOverlap} in~\eqref{eq:alphaDynEndpointBound} we find
	\begin{equation}
		0\leq\alpha_{\rm dyn}(p)
		\leq\frac{\hat p_m(p)}{R_{\rm lock}(p,m)}
		=O_{m,\kappa}\!\left(
		\sqrt{1-p}\,\log\frac{1}{1-p}\right),
		\qquad
		\lim_{p\to1}\alpha_{\rm dyn}(p)=0.
		\label{eq:alphaDynHighOverlap}
	\end{equation}
	Thus every fixed $\alpha>0$ lies in the dynamical one-step phase sufficiently
	close to $p=1$.

	The static line has a different but equally simple $p \to 1$ limit. As in the $p \to 1$ limit the static transition is always locked, we impose $q=p$ and $\hat q=\hat p$. Equation~\eqref{eq:alphaStatMain} reduces to
	\begin{equation}
		\alpha_{{\rm stat}}(p)
		=-\frac{\Psi_{S, \rm lock}(p)}{\Psi_{E, \rm lock}(p)}.
	\end{equation}
	where
	\begin{subequations}
		\label{eq::Psi_locked}
		\begin{align}
			\Psi_{S,\rm lock}(p) &= \frac{1}{2} p\hat p	+ \frac1{m^2}	\left[ \log I_S-\int dP_S(x)\log Z_S(x) \right] \,, \\
			\Psi_{E, \rm lock}(p) &= \frac1{m^2} \left[ \log I_E- m\frac{ \int Dx\,\mathcal \mathcal K(\sqrt p\,x,1-p)^m\log\mathcal \mathcal K(\sqrt p\,x,1-p) }{ I_E } \right] \,.
		\end{align}
	\end{subequations}
	As $p\to1$, it is easy to show that, using the scaling~\eqref{eq:alphaDynEntropicHighOverlap} and $\mathcal K(\sqrt p\,x,1-p)\to\mathds 1_{\{|x|<\kappa\}}$.  Consequently,
	\begin{equation}
		\Psi_{S,\rm lock}(p)\longrightarrow\frac{\log2}{m^2},
		\qquad
		\Psi_{E,\rm lock}(p)\longrightarrow 
		\frac{1}{m^2} \log{\operatorname{erf}\left( \frac{\kappa}{\sqrt{2}} \right)}.
	\end{equation}
	Therefore reminding~\eqref{eq::SAT/UNSAT}
	\begin{equation}
		\lim_{p\to1^-}\alpha_{\rm stat}(p)
		=-\frac{\log2}{\log \operatorname{erf}\left( \frac{\kappa}{\sqrt{2}} \right)}
		=\alpha_{\rm SAT}(\kappa) \,.
		\label{eq:alphaStatHighOverlap}
	\end{equation}
	the static transition in the limit $p\to 1$ tends to the SAT/UNSAT.
	
	\section{Full replica symmetry breaking and stability analysis}
	\label{sec:fullRSBInstability}
	
	This section derives the instability conditions of the RS and 1RSB ansatz directly from the full-RSB (fRSB) marginality equation. The stability analysis of the 1RSB solution in particular amounts to investigating its stability against further steps of replica symmetry breaking within either the lower overlap plateau at $q_0 = 0$ (Type-I instability) or the upper overlap plateau at $q_1=q$ (Type-II instability, or Gardner transition)~\cite{MontanariParisiRicciTersenghi2004,Gardner1985}. We also present an analysis of the overlap $q(x)$ obtained solving the discretized fRSB equations.
	
	\subsection{Full-RSB ansatz and saddle point equations}
	The 1RSB ansatz introduced in section~\ref{sec:symmetric1RSB} can be generalized to $k$ steps RSB~\cite{Parisi1979,Parisi1979b,mezard1987spin}, in which it is assumed that the overlap matrix assumes the $k+1$ values $q_0$, $q_1$, $\dots$, $q_k$. We remind here that $\mathds 1_r$ is the $r\times r$ identity matrix and $J_r$ has zero
	diagonal and unit off-diagonal entries. Define as $E_r=\mathds 1_r+J_r$ the all ones $r\times r$ dimensional matrix. The $k$-RSB ansatz corresponds to parameterize the overlap matrix and the conjugated one as
	\begin{subequations}
		\begin{align}
			\boldsymbol Q
			={}&
			\mathds 1_n\otimes
			\left[(1-p)\mathds 1_m+pE_m\right]
			+\sum_{\ell=1}^{k}
			q_\ell\,
			\mathds 1_{nm/y_{\ell-1}}
			\otimes J_{y_{\ell-1}/y_\ell}
			\otimes E_{y_\ell/m}
			\otimes E_m \\
			\nonumber&+
			q_0\,
			J_{nm/y_0}
			\otimes E_{y_0/m}
			\otimes E_m,
			\\
			\widehat{\boldsymbol Q}
			={}&
			\hat p\,\mathds 1_n\otimes J_m
			+\sum_{\ell=1}^{k}
			\hat q_\ell\,
			\mathds 1_{nm/y_{\ell-1}}
			\otimes J_{y_{\ell-1}/y_\ell}
			\otimes E_{y_\ell/m}
			\otimes E_m+
			\hat q_0\,
			J_{nm/y_0}
			\otimes E_{y_0/m}
			\otimes E_m.
		\end{align}
	\end{subequations}
	having defined $y_k = m$. 
	In the small $n$ limit, one finds that the overlap matrix $\boldsymbol{Q}$ is parameterized by a stepwise function $q(y)$ in the interval $y\in [0, m]$ where
	\begin{equation}
		\begin{aligned}
			q(y) &= q_\ell \,, \qquad x \in [y_{\ell-1}, y_\ell)\,,\qquad  \ell = 0, \dots, k \\
			q(y_k) &= p \,,
		\end{aligned}
	\end{equation}
	having defined $y_{-1} \equiv 0$.
	Similarly the same holds for the conjugated matrix $\widehat{\boldsymbol{Q}}$. In the large number of steps limit $q(x)$ tends to a continuous function. This is what is called full-RSB Ansatz (fRSB). Let
	\begin{equation}
		\mathcal N_v(h)=\frac{e^{-h^2/(2v)}}{\sqrt{2\pi v}}
		\quad(v>0),
		\qquad
		\mathcal N_0(h)=\delta(h).
	\end{equation}
	Following~\cite{AnnesiMalatestaZamponi2025} one finds that the free entropy can be written as
	\begin{subequations}
		\begin{align}
			\phi_m^{\rm fRSB} &= C_m^{\rm fRSB} + \alpha G_m^{\rm fRSB} \\
			C_m^{\rm fRSB} &= \int dh \, \mathcal{N}_{\hat q_0}(h) f_E(\hat q_0, h)\\
			G_m^{\rm fRSB} &= \int dh \, \mathcal{N}_{q_0}(h) f_E(q_0, h)
		\end{align}
	\end{subequations}
	where $f_S$ and $f_E$ satisfy Parisi's equation
	\begin{subequations}
		\label{eq::Parisi}
		\begin{align}
			\dot f_S(\hat q, h) &= -\frac{1}{2} \left[ f''_S(\hat q, h) + \hat y(\hat q) f_S'(\hat  q, h)^2 \right]\\ 
			\dot f_E(q, h) &= -\frac{1}{2} \left[ f''_E(q, h) + y(q) f_E'(q, h)^2 \right]
		\end{align}
	\end{subequations}
	with initial conditions
	\begin{subequations}
		\label{eq:fullRSBLocalPotentials_initial_conditions}
		\begin{align}
			f_E(q_k,h)
			&=\frac1m\log\int Dv\,
			\mathcal K\left(h+\sqrt{p-q_k}\,v,1-p\right)^m,\\
			f_S(\hat q_k,h)
			&=\frac1m\log\int Dt\,
			\left[2\cosh\left(h+\sqrt{\hat p-\hat q_k}\,t\right)\right]^m.
		\end{align}
	\end{subequations}
	In~\eqref{eq::Parisi} we have denoted with a upper dot the derivative with respect to the first argument and with a prime the derivative with respect to the second. Moreover we have denoted by $y(q)$ and $\hat y(\hat q)$ respectively the inverse function of $q(y)$ and $\hat q(y)$. 
	
	The saddle point equations can be obtained by differentiating the free entropy with respect to $q(y)$ and $\hat q(y)$ using the approach of~\cite{Duplantier_1981}. One finds
	\begin{subequations}
		\label{eq::saddle_point_fullRSB}
		\begin{align}
			\hat q(y) &= \alpha \int dh \, P_E(q, h) \, f_E'(q, h)^2\,, \\ 
			q(y) &= \int dh \, P_S(\hat q, h) \, f_S'(\hat q, h)^2\,,
		\end{align}
	\end{subequations}
	where $P_S$ and $P_E$ satisfy a Fokker-Plank equation
	\begin{subequations}
		\label{eq::PE_PS}
		\begin{align}
			\dot P_S(\hat q, h) &= \frac{1}{2} \left[ P''_S(\hat q, h) - 2\hat y(\hat q) (P_S(\hat q, h) f_S'(\hat q, h))' \right]\,, \\
			\dot P_E(q, h) &= \frac{1}{2} \left[ P''_E(q, h) - 2 y(q) (P_E(q, h) f_E'(q, h))' \right]\,,
		\end{align}
	\end{subequations}
	with initial condition respectively $P_S(\hat q_0, h) = \mathcal{N}_{\hat q_0}(h)$ and $P_E(q_0, h) = \mathcal{N}_{q_0}(h)$.
	
	\paragraph{Numerical solution.}
	We solve Eqs.~\eqref{eq::saddle_point_fullRSB} on $k=100$ or $200$ equispaced breakpoints $y_\ell=\ell m/k$, propagating $f_S$, $f_E$, $P_S$ and $P_E$ on a grid in $h$ of spacing $10^{-2}$ ($k=100$) or $1/150$ ($k=200$) with the same techniques illustrated in~\cite{AnnesiMalatestaZamponi2025}. The only difference is that the top value $q(m)=p$ is fixed, and $\hat q_k$ is found by solving an implicit equation that depends on $p$. The other overlaps are updated by damped iteration. Two features of the discretized problem need
	care. 
	
	The first is \emph{locking}. When the upper part of $q(y)$ reaches $p$, the
	constraints $q(y)\leq p$ and $\hat q(y)\leq\hat q_k$ become active. On the
	resulting plateau, $q(y)=p$ and $\hat q(y)=\hat q_k$ for $y_J\leq y\leq m$, the
	energetic equation for $\hat q$ is replaced by the inequality
	$\alpha\int dh\,P_E\,f_E'^2\geq\hat q_k$. This is the full-RSB form of the
	locking condition~\eqref{eq:lockingMain}: the explicit derivative of the free
	entropy with respect to the top overlap, $\tfrac{m-1}{2}\bigl(\alpha\int
	dh\,P_E\,f_E'^2-\hat q_k\bigr)$, must be non-negative on a locked plateau.
	
\begin{figure}[!t]
		\centering
		\safeincludegraphics[width=0.5\textwidth]{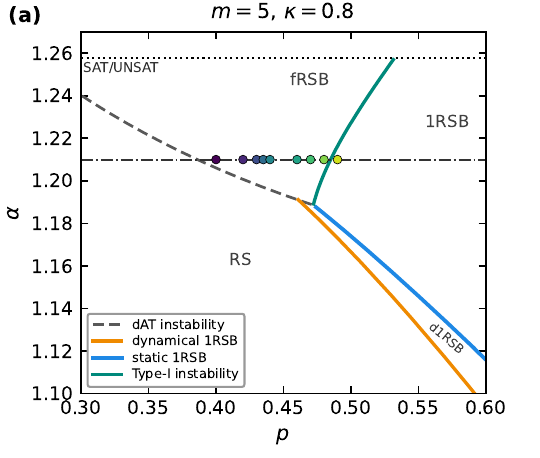}%
		\safeincludegraphics[width=0.5\textwidth]{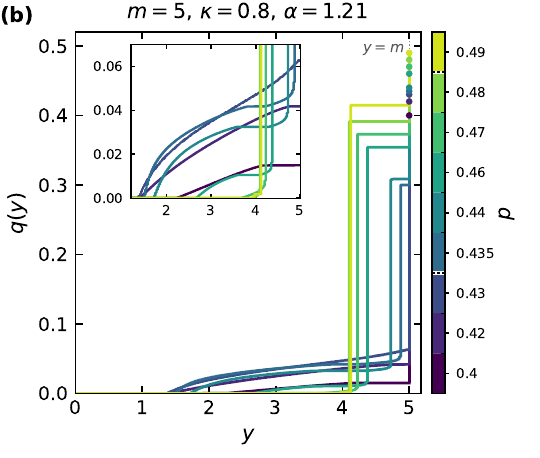}
		\caption{From one step to full RSB at $m=5$, $\kappa=0.8$. (a) Phase diagram of
			Fig.~\ref{fig:phaseDiagramsM5}(b) on the range $0.30\leq p\leq0.60$: dAT
			(gray dashed), dynamical (orange) and static (blue) 1RSB lines, Type-I instability
			(teal), SAT/UNSAT (dotted). The dash-dotted line is the cut $\alpha=1.21$ of panel
			(b), and the dots on it are the values of $p$ shown there, with the same colors.
			(b) Full-RSB solutions $q(y)$ at $\alpha=1.21$ for nine values of $p$ between $0.40$
			and $0.49$, $k=200$ breakpoints. In every
			curve $q(y)$ jumps to $q(m)=p$ exactly at $y=m=5$ (dots). At $p=0.49$ the solution is in the 1RSB phase. Below the Type-I line ($p\simeq0.485$) a continuous part grows under the jump. For
			$p\lesssim0.432$ the upper plateau has disappeared and $q(y)$ is continuous. Below the dAT line ($p\simeq0.386$) the solution is annealed $q=0$. Inset: zoom over the continuous parts of the $q(y)$.}
		\label{fig:fullRSBNumerics}
	\end{figure}

\begin{figure}[!t]
		\centering
		\safeincludegraphics[width=0.5\textwidth]{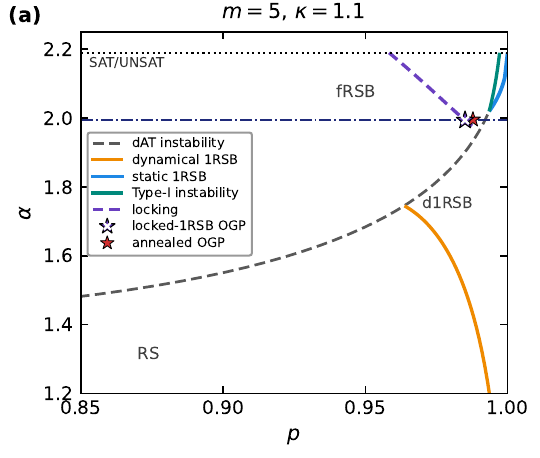}%
		\safeincludegraphics[width=0.5\textwidth]{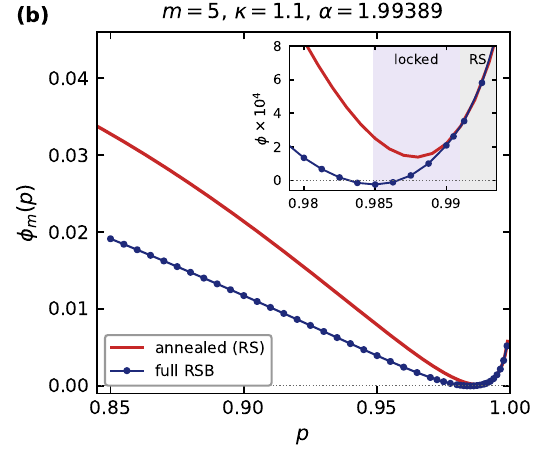}
		\caption{$m=5$, $\kappa=1.1$ case. (a) Phase diagram of
			Fig.~\ref{fig:phaseDiagramsM5}(c) on the range $0.85\leq p\leq1$:
			dAT (gray dashed), dynamical (orange) and static (blue) 1RSB lines, Type-I
			instability (teal), SAT/UNSAT (dotted), and the locked-1RSB and annealed OGP points (stars). The dash-dotted line is $\alpha=1.99389$, the cut of panel (b). (b) Entropy of $5$-cliques at $\alpha=1.99389$:
			annealed (red, Eq.~\eqref{eq:phiAnnMain}) and fRSB (blue, $k=100$). Inset: high-overlap zoom. Shading:
			locked upper plateau ($q=p$) and RS region, where the full-RSB solution is the
			annealed one.}
		\label{fig:fullRSBEntropy}
	\end{figure}

\begin{figure}[!t]
		\centering
		\safeincludegraphics[width=\textwidth]{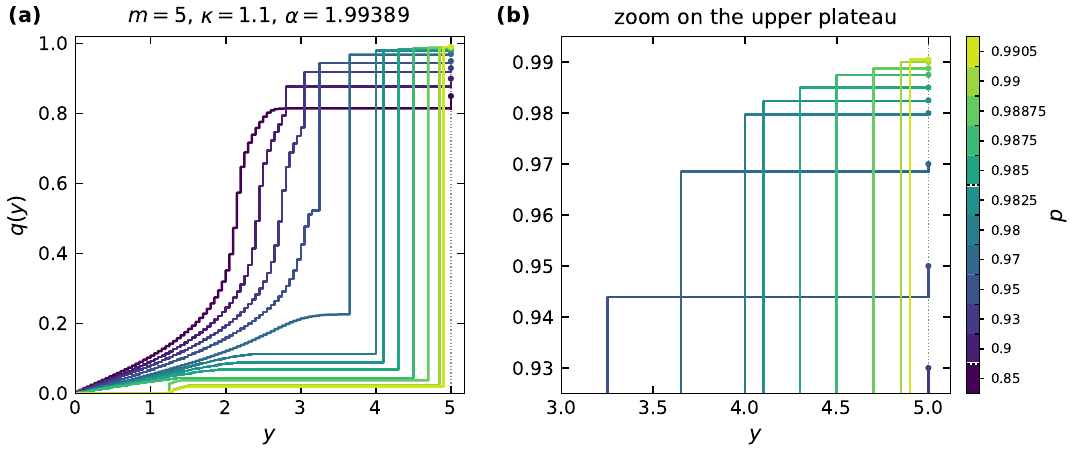}
		\caption{Full-RSB profiles $q(y)$ at $m=5$, $\kappa=1.1$, $\alpha=1.99389$, for a
			selection of the values of $p$ of Fig.~\ref{fig:fullRSBEntropy}b (colors; $k=100$
			breakpoints).
			(a) Full range; (b) zoom on the upper plateau. Dots: $q(m)=p$ at $y=m=5$. For
			$p\lesssim0.89$, $q(y)$ is continuous and rises steeply to a plateau below $p$. For
			$0.90\lesssim p\leq0.9825$ it jumps, at a position $y_J$, from a continuous part to an upper plateau slightly below $p$, and then to $p$ at
			$y=m$. For $p\geq0.985$ the upper plateau is locked, $q(y)=p$ for $y_J\leq y\leq m$.
			The dashed marks on the color bar fall at the onset of the jump, $p\simeq0.895$, and
			at the locking point $p\simeq0.9849$. For $p\gtrsim0.991$ the solution is
			annealed (not shown).}
		\label{fig:qxKappa1p1}
	\end{figure}

	The second is the \emph{position of a jump}. When $q(y)$ jumps from a continuous part to an upper plateau close to or equal to $p$, a level next to the jump can sit on either side of it. The discretized equations then have one solution for each position $y_J$ of the jump on the grid, all with residuals at the level of the iteration tolerance but with different entropies. The jump is a breakpoint of $q(y)$, like $y$ in the one-step ansatz, and its position is fixed variationally by minimizing $\phi_m^{\rm fRSB}$ over $y_J$, i.e.\ by the vanishing of the complexity of the corresponding states. Since $q(y)$ and $\hat q(y)$ make the fRSB free entropy stationary $d\phi_m^{\rm fRSB}/dy_J = \partial\phi_m^{\rm fRSB}/\partial y_J$, which is cheap to evaluate and is used to move the jump until it changes sign. The jump is observed whenever one enters the fRSB phase coming from a 1RSB phase, crossing a type I or a type II instability line. An example is given in Figure~\ref{fig:fullRSBNumerics}(b) where we follow the solution at $m=5$, $\kappa=0.8$ and fixed $\alpha=1.21$ along several values of the overlap $p$ between the clones starting from the 1RSB phase down to the dAT line. Panel (a) shows for convenience the cut in the phase diagram of Figure~\ref{fig:phaseDiagramsM5}(b) we are examining. In particular:
	\begin{itemize}
		\item For $p\geq0.49$ the solution is 1RSB;
		\item For $p\simeq0.485$, a continuous part opens below the jump: the lower plateau of the one-step solution becomes a continuous function, as predicted by the Type-I instability see Section~\ref{sec::instability_lines}. The support of the continuous part of $q(y)$ grows as $p$ decreases, while the jump moves progressively towards $y=m$.
		\item At $p\simeq0.432$, $y_J \to m$: below this value $q(y)$ is a genuine continuous fRSB function. 
		\item Keeping decreasing $p$, one reaches the dAT line at $p\simeq 0.386$ below which the annealed solution $q=0$ is recovered.
	\end{itemize}
	A second example is given in Figure~\ref{fig:fullRSBEntropy}, where we follow the solution at $m=5$ and $\kappa=1.1$ along $\alpha=1.99389$. This value is essentially the OGP transition predicted by the locked 1RSB solution. For this value of $\kappa$, however, the locked 1RSB solution is Type-I unstable (Sec.~\ref{sec:stabilityMain}), so its prediction is not exact; as we will see, it is nevertheless a very good approximation of the true value. Panel (a) shows the cut in the phase diagram of Figure~\ref{fig:phaseDiagramsM5}(c), and panel (b) compares the full-RSB entropy with the annealed one. The full-RSB entropy is negative in the window $0.9832<p<0.9866$, while the annealed one stays positive: at this $\alpha$ the $5$-OGP is present, although the annealed estimate does not detect it. The full-RSB entropy is, however, only slightly negative, with a minimum $\phi_5^{\rm fRSB}\simeq-2.35\times10^{-5}$ at $p\simeq0.985$. Therefore the true OGP transition, where this minimum vanishes, is expected to differ only slightly from the one predicted by the locked 1RSB solution. Figure~\ref{fig:qxKappa1p1} shows the corresponding profiles $q(y)$. In particular:
	\begin{itemize}
		\item For $p\lesssim0.89$, $q(y)$ is continuous;
		\item For $0.90\lesssim p\lesssim0.9825$, $q(y)$ jumps from a continuous part to an upper plateau slightly below $p$. The position of the jump $y_J$ is very similar to the optimal breaking parameter $y$ of the locked 1RSB solution;
		\item At $p\simeq0.9849$ the upper plateau locks, $q(y)=p$ for $y_J\leq y\leq m$, on top of a small continuous part. This is the full-RSB solution that replaces the Type-I unstable locked one-step saddle;
		\item For $p\gtrsim0.991$, $y_J$ reaches $m$ and the solution becomes annealed one.
	\end{itemize}
	
	In the next subsection we will show how to compute analytically the instability lines. 
	
	\subsection{Instability lines} \label{sec::instability_lines}
	
	The instability of the ansatz can be obtained by deriving once with respect to $y$ each one of the two saddle point equations in~\eqref{eq::saddle_point_fullRSB}. Following~\cite{franz2017, AnnesiMalatestaZamponi2025} we use the fact that
	\begin{equation}
		\frac{\partial}{\partial y}\int dh\,P_E(q(y),h)\,g(y,h)=\int dh\,P_E(q(y),h)\,\Omega(y,h)\,g(y,h)
	\end{equation}
	where $\Omega(y,h)$ is the differential operator
	\begin{equation}
		\Omega(y,h)=\frac{\partial}{\partial y}+\frac{1}{2} \frac{dq}{dy}\left(\frac{\partial^{2}}{\partial h^{2}}+2y f_E'(q(y),h)\frac{\partial}{\partial h}\right)\,.
	\end{equation}
	and analogously for the entropic potential. One finds
	\begin{subequations}
		\begin{align}
			\frac{d\hat q}{dy} &= \alpha \frac{dq}{dy} \int dh \, P_E(q, h) \, f_E''(q, h)^2\,, \\ 
			\frac{dq}{dy} &= \frac{d\hat q}{dy} \int dh \, P_S(\hat q, h) \, f_S''(\hat q, h)^2\,.
		\end{align}
	\end{subequations}
	Combining both equations together and assuming $\frac{dq}{dy} \ne 0$ we find the equation
	\begin{equation}
		1=\alpha\,\chi_S(\hat q)\chi_E(q).
		\label{eq:fullRSBScalarCriterion}
	\end{equation}
	where
	\begin{subequations}
		\label{eq:fullRSBUpperResponses}
		\begin{align}
			\chi_E(q) &= \int dh \, P_E(q, h) \, f_E''(q, h)^2 \\
			\chi_S(\hat q)	&=\int dh \, P_S(\hat q, h) \, f_S''(\hat q, h)^2.
		\end{align}
	\end{subequations}
	This equation evaluated on a specific ansatz gives the instability condition for the ansatz itself. In the next subsections we will compute the instability of the Annealed solution (i.e. an RS ansatz with $q=0$) and of the 1RSB solution. This last instability is obtained by perturbing the 1RSB solution either on the lower or the upper plateau, i.e. evaluating~\eqref{eq:fullRSBScalarCriterion} either on $(q_0, \hat q_0)$ or on $(q_1, \hat q_1)$.

	\subsubsection{Annealed instability}
	
	At the annealed saddle $q=\hat q=0$, both field distributions $P_E$ and $P_S$ in~\eqref{eq::PE_PS} are delta functions. Therefore 
	\begin{subequations}
		\begin{align}
			\chi_E^{\rm Ann} &= \left(W_E^{\rm Ann} \right)^2 \\
			\chi_S^{\rm Ann}	&= \left(W_S^{\rm Ann} \right)^2 \,,
		\end{align}
	\end{subequations}
	where
	\begin{equation}
		\label{eq::W_E_W_Sann}
		W_E^{\rm Ann}=\left.\partial_h^2f_E(0,h)\right|_{h=0},
		\qquad
		W_S^{\rm Ann}=\left.\partial_h^2f_S(0,h)\right|_{h=0}.
	\end{equation}
	Differentiating the logarithms in
	Eq.~\eqref{eq:fullRSBLocalPotentials_initial_conditions} gives
	\begin{subequations}
		\begin{align}
			W_E^{\rm Ann} &= \frac{\int Dz\,\left[ (m-1)\mathcal K^{m-2}(\mathcal K')^2 +\mathcal K^{m-1}\mathcal K''\right]}{\int Dz\,\mathcal K^m} -m\left[ \frac{\int Dz\,\mathcal K^{m-1}\mathcal K'} {\int Dz\,\mathcal K^m}\right]^2 \,,\\
			W_S^{\rm Ann} &= 1 + (m-1) \frac{\int Dt\,\left[2\cosh\left(\sqrt{\hat p}\,t\right)\right]^m \tanh^2\left(\sqrt{\hat p}\,t\right) }{\int Dt\,\left[2\cosh\left(\sqrt{\hat p}\,t\right)\right]^m}\,.
		\end{align}
		\label{eq:fullRSBRSEnergeticResponse}
	\end{subequations}
	Here $\mathcal K'=\partial_\mu\mathcal K$,
	$\mathcal K''=\partial_\mu^2\mathcal K$, and every kernel and derivative in
	the integrals is evaluated at $(\sqrt p\,z,1-p)$.  Note that for the symmetric binary perceptron the last squared term vanishes because $\mathcal K$ is even and $\mathcal K'$ is odd. Note also that by using the saddle point equations (see~\eqref{eq:sym1RSBpEq} with $q=0$), the entropic contribution can be simplified as
	\begin{equation}
		W_S^{\rm Ann} = 1 + (m-1)p	
	\end{equation}
	Substitution in Eq.~\eqref{eq:fullRSBScalarCriterion} yields
	\begin{equation}
		1=\alpha \chi_E^{\rm Ann}\chi_S^{\rm Ann} \,,
		\label{eq:fullRSBRSCriterion}
	\end{equation}
	which reproduces the usual scalar dAT condition~\cite{deAlmeidaThouless1978}.

	\subsubsection{Type II instability of the 1RSB ansatz} 

Consider now $k=1$, i.e. a 1RSB ansatz. We now evaluate the instability equation~\eqref{eq:fullRSBScalarCriterion} at the nonzero one-step plateau $(q,\hat q)=(q_1,\hat q_1)$ using the ansatz $q_0 = \hat q_0 = 0$. This is also called \emph{Gardner transition} or \emph{type II instability}~\cite{MontanariParisiRicciTersenghi2004}. It is useful to add a common local field $u$ to the definitions of $Z_E$ and $Z_S$
\begin{subequations}
	\label{eq:fullRSBShiftedPartitionFunctions}
	\begin{align}
		Z_E(x;u)
		&=\int Dv\,
		\mathcal K\left(H_E(v, x)+u,1-p\right)^m,\\
		Z_S(x;u)
		&=\int Dt\,
		\left[2\cosh\left(H_S(t,x)+u\right)\right]^m.
	\end{align}
\end{subequations}
in order to define the quantities
\begin{equation}
	W_E(x)=\left.\frac1m\partial_u^2\log Z_E(x;u)\right|_{u=0},
	\qquad
	W_S(x)=\left.\frac1m\partial_u^2\log Z_S(x;u)\right|_{u=0}.
	\label{eq:fullRSBLocalCurvatures}
\end{equation}
Changing variables from $h$ to the standard Gaussian $x$ in
Eq.~\eqref{eq:fullRSBUpperResponses} gives
\begin{equation}
	\chi^{\rm 1RSB}_E(q)=\left\langle W^2_E(x)\right\rangle_E,
	\qquad
	\chi^{\rm 1RSB}_S(\hat q)=\left\langle W^2_S(x)\right\rangle_S.
	\label{eq:fullRSBUpperResponsesGaussian}
\end{equation}
$W_E$ and $W_S$ can be expressed as
\begin{subequations}
	\label{eq::definitionsW}
	\begin{align}
		W_E(x) &= \ell_E'(x) + m \left[ c_E(x) - m^2_E(x)\right]\\  
		W_S(x)&=1-c_S(x)+m \left[c_S(x)- m^2_S(x)\right] \,,
	\end{align}
\end{subequations}
where we have used the definitions of $m_S$ and $c_S$ in~\eqref{eq::def_ms_cs}in~\eqref{eq:sym1RSBrhoE} and the equivalent ones for $m_E$ and $c_E$~\eqref{eq::def_me_ce}. We have also introduced the quantity
\begin{equation}
	\ell_E'(x) \equiv \frac{\int Dv\, \mathcal K^{m}(H_E(\nu, x), 1-p) \ell'(H_E(\nu, x), 1-p)}{Z_E(x)} 
\end{equation}
This turns Eq.~\eqref{eq:fullRSBScalarCriterion} into
\begin{equation}
	1=\alpha
	\left\langle W^2_S(x)\right\rangle_S
	\left\langle W^2_E(x)\right\rangle_E.
	\label{eq:fullRSBUpperGardnerCriterion}
\end{equation}
This condition is equivalent to the so called Gardner transition~\cite{Gardner1985}, appearing in $p$-spin glass models and in the spherical negative perceptron~\cite{franz2017,AnnesiMalatestaZamponi2025}. It is easy to check that for $q=\hat q = 0$ one recovers the instability of the annealed ansatz in~\eqref{eq:fullRSBRSCriterion}.

\subsubsection{Type I instability of the 1RSB ansatz}

Let us now evaluate~\eqref{eq:fullRSBScalarCriterion} in the 1RSB ansatz and at the lower plateau $q_0 = 0$ and $\hat q_0 = 0$. This is usually called \emph{type I instability}~\cite{MontanariParisiRicciTersenghi2004}. Because of the initial condition for $P_S$ and $P_E$ one has
\begin{equation}
P_E(0, h) = \delta(h)\,, \qquad P_S(0, h) = \delta(h)\,.
\end{equation}
Therefore
\begin{equation}
\chi^{\rm 1RSB}_E(0) = \left. f_E''(0, u)^2 \right|_{u=0}\,, \qquad \chi^{\rm 1RSB}_S(0) = \left. f_S''(0, u)^2  \right|_{u=0}\,.
\end{equation}
$f_E(0, u)$ and $f_S(0, u)$ read
\begin{subequations}
\label{eq:fullRSBOuterPotentials}
\begin{align}
	f_E(0, u) &= \frac{1}{y} \log \int Dx \, Z_E(x; u)^{y/m} \equiv F_E(u) \\
	f_S(0, u) &= \frac{1}{y} \log \int Dx \, Z_S(x; u)^{y/m} \equiv F_S(u)\,.
\end{align}
\end{subequations}
Computing the second derivatives and setting $u=0$ 
\begin{subequations}
\label{eq:fullRSBOuterCurvatures}
\begin{align}
	F_E''(0) &=\left\langle W_E(x)\right\rangle_E +y \left[ \left\langle m^2_E(x)\right\rangle_E -  \left\langle m_E(x)\right\rangle_E^2\right],\\
	F_S''(0) &=\left\langle W_S(x)\right\rangle_S +y \left[\left\langle m_S^2(x)\right\rangle_S - \left\langle m_S(x)\right\rangle_S^2 \right]. 
\end{align}
\end{subequations}
Note that $\left\langle m_S(x)\right\rangle_S = 0$. Moreover for the SBP $\left\langle m_E(x)\right\rangle_E = 0$. Substituting the expressions of $W_E$ and $W_S$ one finds
\begin{subequations}
\begin{align}
	F_E''(0) &=\left\langle \ell'_E(x)\right\rangle_E+ m\left\langle c_E(x)\right\rangle_E -(m-y) \left\langle m^2_E(x)\right\rangle_E - y \left\langle m_E(x)\right\rangle_E^2,\\
	F_S''(0) &= 1 + (m-1) \left\langle c_S(x)\right\rangle_S - (m-y)\left\langle m_S^2(x)\right\rangle_S . 
\end{align}
\end{subequations}
Using the saddle point equations~\eqref{eq::SPE_1RSB} moreover
\begin{equation}
F_S''(0) = 1 + (m-1) \, p - (m-y) \, q \,.
\end{equation}
The type I instability is therefore given by the condition
\begin{equation}
1=\alpha\bigl[F_S''(0)F_E''(0)\bigr]^2
.
\label{eq:fullRSBLowerCriterion}
\end{equation}
Again for $q=0$ it is easy to see that this equation reduces to the one of the annealed case, see equation~\eqref{eq:fullRSBRSCriterion}. For convenience, we express the two stability conditions in terms of the eigenvalues
\begin{subequations}
\label{eq:lockedOGPScalarEigenvalues}
\begin{align}
	\Gamma_{\rm I}
	&= \alpha\left[F_E''(0)\right]^2
	-\frac{1}{\left[F_S''(0)\right]^2},
	\label{eq:lockedOGPTypeI}\\
	\Gamma_{\rm II}
	&= \alpha\,\chi_E(q)
	-\frac{1}{\chi_S(\hat q)}.
	\label{eq:lockedOGPTypeII}
\end{align}
\end{subequations}
With this convention, local stability requires both eigenvalues to be negative. Their vanishing corresponds to the Type-I and Type-II instabilities, respectively. At the locked OGP point, these eigenvalues are evaluated at $q=p$ and $\hat q=\hat p$, using the solution of Eq.~\eqref{eq:1RSBBoundaryOGPSystem}.

\section{The large-\texorpdfstring{$m$}{m} limit}
\label{sec:largeM}

In this appendix we study the limit of large clique size $m$ of the phase diagrams of Sec.~\ref{sec:phaseDiagrams}. 
We first compute in Sec.~\ref{sec:largeMym} the dAT, dynamical and static lines which require $y=m$. The equilibrium 1RSB solution and its Type-I and Type-II instabilities and the OGP involve instead an optimized breaking parameter $y<m$, which stays finite when $m\to\infty$. This is studied in Sec.~\ref{sec:largeMfiniteY}. The resulting phase diagrams at $m=\infty$ are shown in Sec.~\ref{sec:largeMphase}. 

\subsection{The \texorpdfstring{$y=m$}{y=m} lines: dAT, dynamical and static transitions}
\label{sec:largeMym}

\subsubsection{dAT line}

The dAT line is given by the annealed instability criterion~\eqref{eq:fullRSBRSCriterion},
\begin{equation}
\alpha_{\rm dAT}(p)=\frac{1}{\left(W_S^{\rm Ann}\,W_E^{\rm Ann}\right)^2}\,,
\qquad
W_S^{\rm Ann}=1+(m-1)p\,.
\end{equation}
Using the initial condition~\eqref{eq:fullRSBLocalPotentials_initial_conditions} at $q_0=0$ and inserting it into the definition of $W_E^{\rm Ann}$ in~\eqref{eq::W_E_W_Sann} we have
\begin{equation}
W_E^{\rm Ann}=\frac{1}{m}\left.\partial_h^2\log\int Dz\,\mathcal K\left(h+\sqrt{p}\,z,1-p\right)^m\right|_{h=0}\,.
\end{equation}
It is convenient to change variable to $g=z+h/\sqrt p$, so that $h+\sqrt p\,z=\sqrt p\,g$ and $Dz=Dg\,e^{gh/\sqrt p-h^2/(2p)}$. With the notation $\mathcal K_p(g)=\mathcal K(\sqrt p\,g,1-p)$ one gets
\begin{equation}
\log\int Dz\,\mathcal K\left(h+\sqrt{p}\,z,1-p\right)^m=-\frac{h^2}{2p}+\log\int Dg\,e^{gh/\sqrt p}\,\mathcal K_p(g)^m\,.
\end{equation}
Differentiating twice with respect to $h$ at $h=0$, and using that $\mathcal K_p$ is even for the SBP, we find
\begin{equation}
W_E^{\rm Ann}=-\frac{1-\langle g^2\rangle_m}{m\,p}\,,
\qquad
\langle g^2\rangle_m=\frac{\int Dg\,g^2\,\mathcal K_p(g)^m}{\int Dg\,\mathcal K_p(g)^m}\,.
\end{equation}
Therefore the dAT line can be written, for every $m$, as
\begin{equation}
\alpha_{\rm dAT}(p)=\left[\frac{m\,p}{1+(m-1)p}\right]^2\frac{1}{\left(1-\langle g^2\rangle_m\right)^2}\,.
\label{eq:largeMdAT}
\end{equation}
For the SBP the maximum of $\mathcal K_p(g)$ is attained only at $g=0$ (see App.~\ref{sec:replicaComputation}). When $m\to\infty$ the measure $Dg\,\mathcal K_p(g)^m$ therefore concentrates on $g=0$ and therefore
\begin{equation}
\lim_{m\to\infty}\alpha_{\rm dAT}(p)=1\,,
\label{eq:largeMdATlimit}
\end{equation}
for every $0<p<1$ and every $\kappa$. 

\subsubsection{Dynamical and static lines}

We now analyze the large $m$ limit of the dynamic and static lines which we remind are obtained by respectively~\eqref{eq:alphaDynMain} and~\eqref{eq:alphaStatMain}, subject to~\eqref{eq:endpointEntropicEquations}. 
Choosing $q=p$ (and therefore $\hat q=\hat p$) in Eq.~\eqref{eq:alphaStatMain}, at fixed $p$, gives an upper bound to the static line, valid for every $m$:
\begin{equation}
0\leq\alpha_{\rm stat}(p)\leq-\frac{\Psi_{S,\rm lock}(p)}{\Psi_{E,\rm lock}(p)}\,,
\label{eq:largeMbound}
\end{equation}
where $\Psi_{S,\rm lock}$ and $\Psi_{E,\rm lock}$ are the entropic and energetic contributions to $\Psi_p(q;\alpha)$ at $q=p$, already defined in~\eqref{eq::Psi_locked}. We now show that, when $m\to\infty$,
\begin{equation}
m^2\,\Psi_{S,\rm lock}(p)=O(1)\,,
\qquad
m^2\,\Psi_{E,\rm lock}(p)\to-\infty\,.
\label{eq:largeMPsiLock}
\end{equation}
Let us start from the entropic part which reads at $q=p$, $\hat q=\hat p$ 
\begin{equation}
m^2\,\Psi_{S,\rm lock}=\frac{m^2}{2}\,p\,\hat p+\log I_S-\frac{m}{I_S} \int Dx\,\left[2\cosh\left(\sqrt{\hat p}\,x\right)\right]^m\,\log 2\cosh\left(\sqrt{\hat p}\,x\right)\,,
\end{equation}
with $I_S=\int Dx\,\left[2\cosh\left(\sqrt{\hat p}\,x\right)\right]^m$. In the large $m$ limit we know that the annealed equation for $\hat p$ in~\eqref{eq:endpointEntropicEquations} As discussed also in App.~\ref{app::annealed_m_large}, at large $m$, $\hat p$ scales as $\hat p=u/m$, with $u$ satisfying~\eqref{eq::fixed_point_annealed_largem}. Rescaling $x \to \sqrt m\,x$, both integrals can be evaluated with Laplace's method and give
\begin{equation}
m^2\,\Psi_{S,\rm lock}=\frac{m}{2}\left(p\,u- x_\star^2\right) +O(1)=O(1)\,.
\end{equation}
as the saddle point equations~\eqref{eq::fixed_point_annealed_largem} impose $x_\star^2 = p u$ and therefore the terms of order $m$ cancel. Consider now the energetic part
\begin{equation}
m^2\,\Psi_{E,\rm lock}=\log \int Dx\,\mathcal K\left(\sqrt p\,x,1-p\right)^m-m\frac{\int Dx \,K_p(x) \log\mathcal K\left(\sqrt p\,x,1-p\right)}{\int Dx\,\mathcal K\left(\sqrt p\,x,1-p\right)^m}\,.
\end{equation}
Defining $V_p(x)=\log\mathcal K_p(0)-\log\mathcal K\left(\sqrt p\,x,1-p\right)$, which is non-negative and vanishes only at $x=0$, it can also be rewritten as
\begin{equation}
m^2\,\Psi_{E,\rm lock}=\log\int Dx\,e^{-m\,V_p(x)}+m\,\frac{\int Dx\,e^{-m\,V_p(x)}\,V_p(x)}{\int Dx\,e^{-m\,V_p(x)}}\,.
\end{equation}
When $m\to\infty$, $e^{-m\,V_p(x)}\to0$ for every $x\ne0$, so that the first term diverges to $-\infty$. The second term instead stays finite: since $V_p(x)\simeq\frac12V_p''(0)\,x^2$ close to $x=0$, with $V_p''(0)>0$, Laplace's method gives $m\langle V_p\rangle\to1/2$. This proves Eq.~\eqref{eq:largeMPsiLock}. The right hand side of Eq.~\eqref{eq:largeMbound} therefore vanishes when $m\to\infty$, and we conclude that, since the dynamical transition precedes the static one, $\alpha_{\rm dyn}(p)\leq\alpha_{\rm stat}(p)$, that at large $m$
\begin{equation}
\lim_{m\to\infty}\alpha_{\rm dyn}(p)=\lim_{m\to\infty}\alpha_{\rm stat}(p)=0
\label{eq:largeMdynstat}
\end{equation}
for every $0<p<1$. In the limit $m\to\infty$ the RS phase, which lies below $\min(\alpha_{\rm stat},\alpha_{\rm dAT})$, and the d1RSB phase, between $\alpha_{\rm dyn}$ and $\alpha_{\rm stat}$, are therefore squeezed to $\alpha=0^+$. At every $\alpha>0$ below the SAT/UNSAT transition the clique entropy can be instead described by a 1RSB saddle with a breaking parameter $y<m$, which we study in the next section.

\subsection{Large \texorpdfstring{$m$}{m} limit the 1RSB solution with \texorpdfstring{$y<m$}{y<m}}
\label{sec:largeMfiniteY}

\begin{figure}[!t]
\centering
\safeincludegraphics[width=\textwidth]{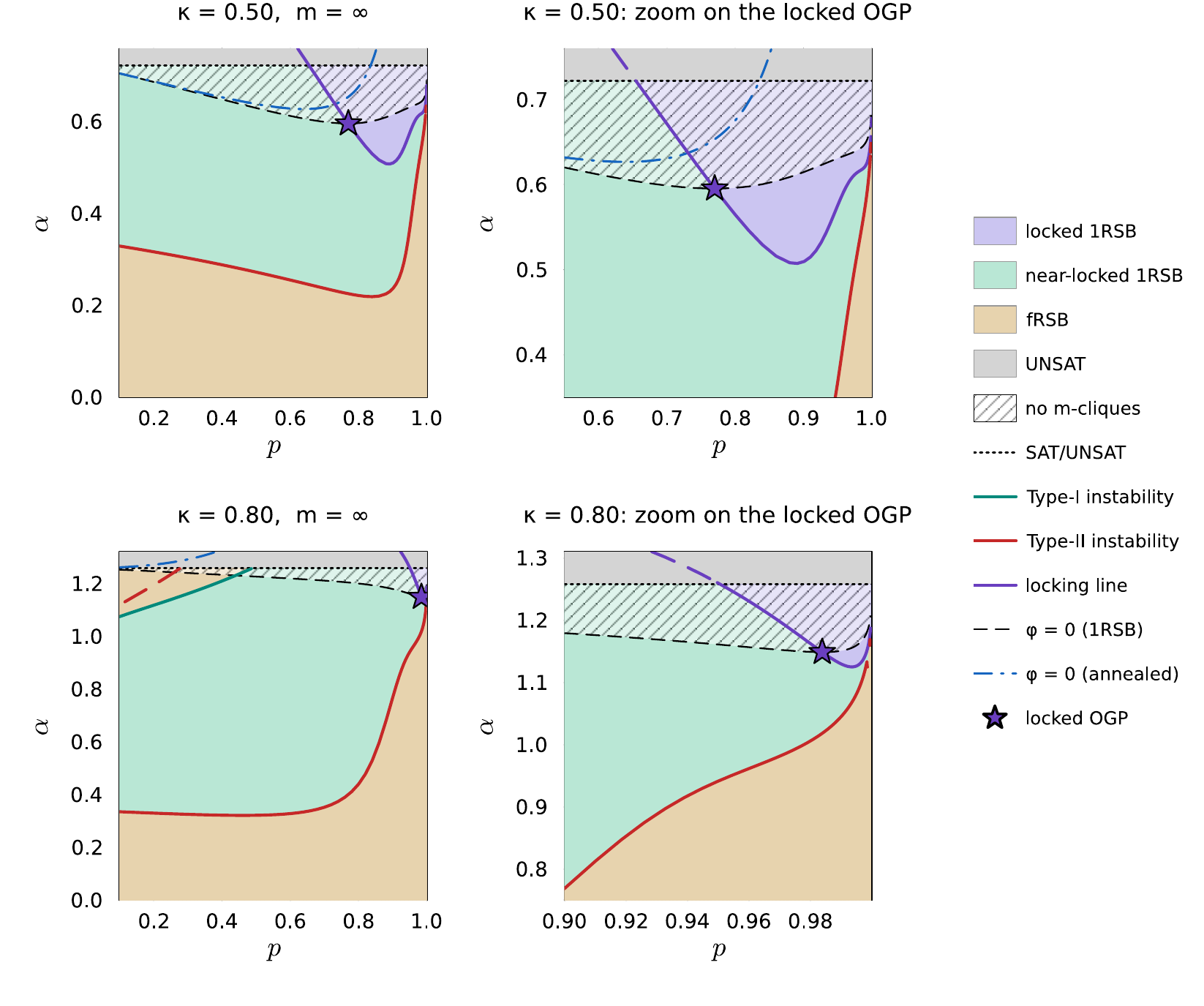}
\caption{Phase diagrams at $m=\infty$ in the $(p,\alpha)$ plane for
	$\kappa=0.5$ (top) and $\kappa=0.8$ (bottom); right: zoom on the locked OGP (star). The phases and the lines are described in Sec.~\ref{sec:largeMphase}. Dashed portions of the Type-I, Type-II and locking lines lie in the fRSB region or above the SAT/UNSAT transition (black dotted horizontal line) and are unphysical. In the hatched region there are no $m$-cliques (OGP gap). The blue dash-dotted line is the zero-entropy line of the annealed estimate at $m=\infty$. At both margins the locked OGP lies in the stable 1RSB region and therefore gives the exact estimate of the OGP, as it is the only minimum of the zero 1RSB entropy line. As anticipated in the discussion after of equation~\eqref{eq:1RSBLockedAlphaDerivative} notice how the zero 1RSB entropy line intersects the locking line with zero slope.}
\label{fig:largeMphaseA}
\end{figure}

\subsubsection{The free entropy and the nearly locked solution}

Consider the 1RSB entropy in~\eqref{eq::free_entropy_1RSB_q0=0}. When $y<m$ and $m \to \infty$ the order parameters scale as
\begin{equation}
\begin{aligned}
	\hat p&=\hat q+\frac{\delta\hat p}{m}\,, \\
	q&=p-\frac{\delta q}{m} ,
\end{aligned}
\label{eq:largeMscaling}
\end{equation}
with $\delta\hat p,\delta q\geq0$ and $\hat q$ all finite. The 1RSB locked solution (see section~\ref{sec:1RSBLocking}) is obtained setting $\delta\hat p=\delta q=0$. We call \emph{nearly-locked} a solution having $\delta \hat p>0$ and $\delta q>0$. Inserting Eq.~\eqref{eq:largeMscaling} in Eq.~\eqref{eq:phi1RSBmain} we have for large $m$
\begin{equation}
\begin{split}
	\phi^{\rm 1RSB}_\infty={}&-\frac{1+(y-1)p}{2}\,\hat q-\frac{p\,\delta\hat p+\delta q\,\hat q}{2} +\frac{1}{y}\log\int Dx\,e^{y \Lambda_S(x)}
	+\frac\alpha y\log\int Dx\,e^{y \Lambda_E(x)} .
\end{split}
\label{eq:largeMphiInf}
\end{equation}
where
\begin{equation}
\begin{aligned}
	\Lambda_S(x)&=\max_s\left[-\frac{s^2}{2} + \log2\cosh \left(\sqrt{\delta\hat p} \, s+ \sqrt{\hat q} x \right)\right] \,, \\
	\Lambda_E(x)&=\max_s\left[-\frac{s^2}{2} + \log\mathcal K\left(\sqrt{\delta q} \, s + \sqrt{q} x,1-p\right)\right].
\end{aligned}	
\label{eq:largeMFE}
\end{equation}
When $\delta\hat p=\delta q=0$ the previous expression correctly reduces to the locked action~\eqref{eq:1RSBBoundaryFreeEntropy}. 
Notice that at finite $m$ the locking line exists only where its optimal breaking parameter satisfies $y_{\rm lock}(p)\leq m$, and it ends on the static line, where $y_{\rm lock}(p)=m$. When $m\to\infty$ this condition is not present anymore.

\subsubsection{Type I and II stability}

In order to study the stability of the 1RSB solution at large $m$, we need the large-$m$ behaviour of the quantities entering in the definitions of Type-I (see Eq.~\eqref{eq:fullRSBLowerCriterion}) and Type-II (see Eq.~\eqref{eq:fullRSBUpperGardnerCriterion}) lines, namely $W_S$, $W_E$ and $F''_S$ and $F''_E$. Since $Z_S(x)^{y/m}\to e^{y\Lambda_S(x)}$ and $Z_E(x)^{y/m}\to e^{y\Lambda_E(x)}$, the averages~\eqref{eq:sym1RSBTiltedAverages} become
\begin{equation}
\langle A\rangle_S=\frac{\int Dx\,e^{y\Lambda_S(x)}\,A(x)}{\int Dx\,e^{y\Lambda_S(x)}}\,,
\qquad
\langle A\rangle_E=\frac{\int Dx\,e^{y\Lambda_E(x)}\,A(x)}{\int Dx\,e^{y\Lambda_E(x)}}\,.
\end{equation}
Consider now the local quantities $m_S$, $c_S$ of Eq.~\eqref{eq::def_ms_cs}, $m_E$, $c_E$ of Eq.~\eqref{eq::def_me_ce} and $\ell'_E$. Rescaling $t=\sqrt m\,s$ (and $v=\sqrt m\,s$ in the energetic ones), the integrals over $t$ and $v$ are dominated at large $m$ by the maximizers $s_S(x)$ and $s_E(x)$ in Eqs.~\eqref{eq:largeMFE}, where the fields $H_S$ and $H_E$ take the values
\begin{equation}
H_S^\star(x)=\sqrt{\delta\hat p}\,s_S(x)+\sqrt{\hat q}\,x\,,
\qquad
H_E^\star(x)=\sqrt{\delta q}\,s_E(x)+\sqrt{q}\,x\,.
\end{equation}
Therefore
\begin{equation}
\begin{aligned}
	&m_S\to\tanh H_S^\star\,,\qquad c_S\to\tanh^2H_S^\star\,,\\
	&m_E\to\ell(H_E^\star)\,,\qquad c_E\to\ell^2(H_E^\star)\,,\qquad
	\ell'_E\to\ell'(H_E^\star)\,,
\end{aligned}
\end{equation}
where $\ell$ is defined in Eq.~\eqref{eq:sym1RSBell} and $\ell'=\partial_\mu\ell$ (we omit for simplicity the second argument $1-p$). The differences $c_S-m_S^2$ and $c_E-m_E^2$ must be treated with care as they are of order $1/m$, and they are given by the Gaussian fluctuations of $s$ around the maximum. Consider for instance the energetic part. At fixed $x$, after the rescaling $v=\sqrt m\,s$ the averages over $v$ in Eq.~\eqref{eq::def_me_ce} are averages over $s$ with weight
\begin{equation}
d\mu_E(s)\propto ds\,e^{m\,g_E(s)}\,,
\qquad
g_E(s)=-\frac{s^2}{2}+\log\mathcal K\left(\sqrt{\delta q}\,s+\sqrt q\,x,1-p\right),
\end{equation}
so that $m_E=\langle\ell(H_E)\rangle_{\mu_E}$ and $c_E-m_E^2={\rm Var}_{\mu_E}\left[\ell(H_E)\right]$. For large $m$ the weight concentrates on the maximizer $s_E(x)$ of $g_E$. Expanding $g_E(s)\simeq g_E(s_E)-\frac12A_E\,(s-s_E)^2$, with
\begin{equation}
A_E=-g_E''(s_E)=1-\delta q\,\ell'(H_E^\star)>0
\end{equation}
the variable $s-s_E$ is Gaussian with variance $1/(m A_E)$, up to corrections of relative order $1/m$. Expanding $\ell(H_E)\simeq\ell(H_E^\star)+\sqrt{\delta q}\,\ell'(H_E^\star)\,(s-s_E)$ we get
\begin{equation}
m( c_E-m_E^2) =\frac{\delta q\,\ell'(H_E^\star)^2}{A_E}+O\left(\frac{1}{m}\right).
\end{equation}
The entropic part is obtained in the same way. In summary
\begin{equation}
m\left(c_S-m_S^2\right)\to\frac{\delta\hat p\,\left(1-\tanh^2H_S^\star\right)^2}{1-\delta\hat p\,\left(1-\tanh^2H_S^\star\right)}\,,
\qquad
m\left(c_E-m_E^2\right)\to\frac{\delta q\,\ell'(H_E^\star)^2}{1-\delta q\,\ell'(H_E^\star)}\,,
\label{eq:largeMfluct}
\end{equation}
\begin{figure}[!t]
\centering
\safeincludegraphics[width=\textwidth]{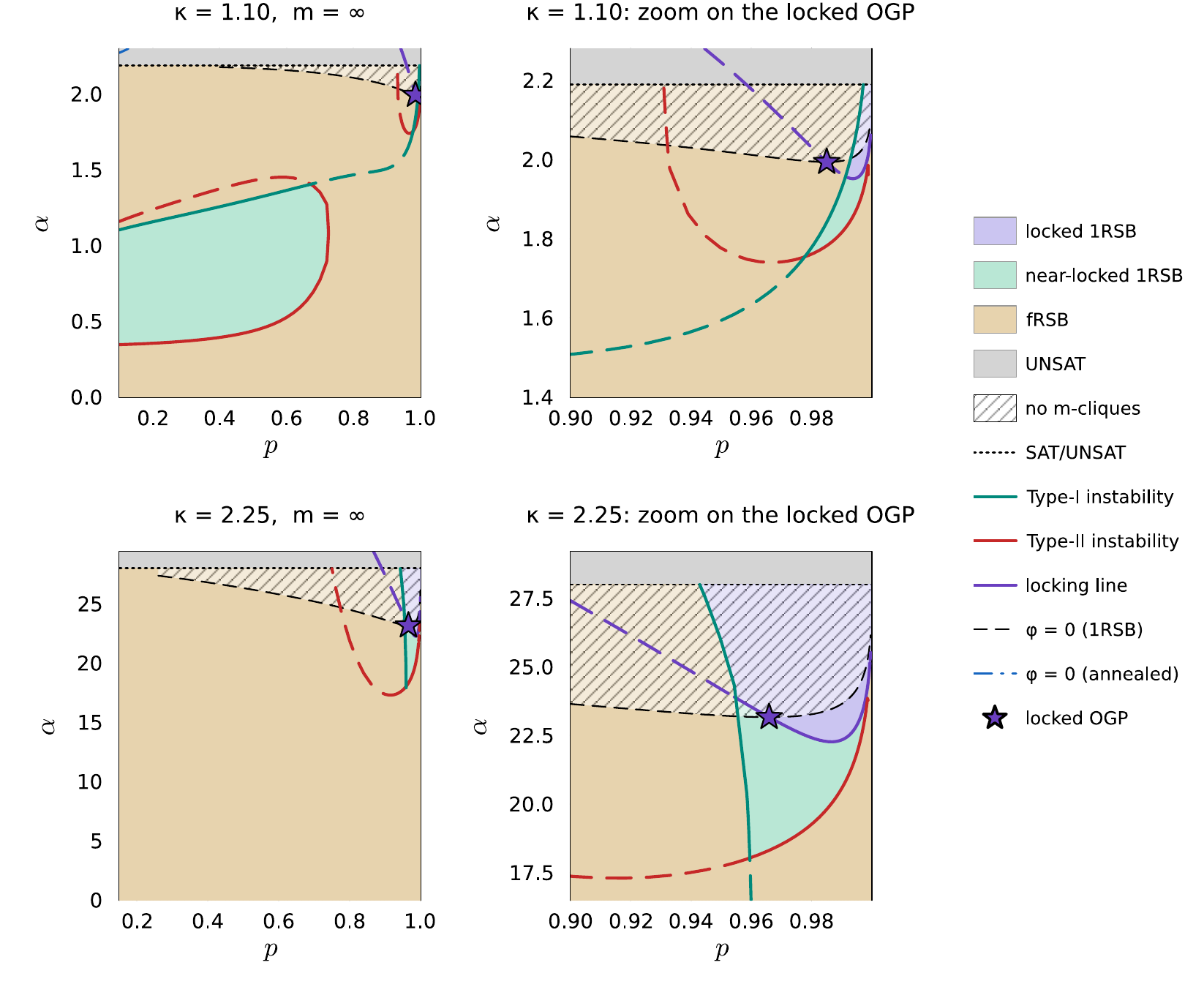}
\caption{As in Fig.~\ref{fig:largeMphaseA}, for $\kappa=1.1$ (top) and
	$\kappa=2.25$ (bottom). The phases and the lines are described in
	Sec.~\ref{sec:largeMphase}. Dashed portions of the Type-I, Type-II and locking
	lines lie in the fRSB region or above the SAT/UNSAT transition (black dotted horizontal line) and are unphysical. In the hatched region there are
	no $m$-cliques (OGP gap). At $\kappa=1.1$ the locked OGP
	lies above the Type-I instability line, in the fRSB region: its one-step
	estimate is unstable (see Fig.~\ref{fig:fullRSBEntropy}b for the full-RSB
	solution at $m=5$). At $\kappa=2.25$ it instead lies in the stable one-step region and therefore gives the exact estimate of the OGP. As anticipated in the discussion after of equation~\eqref{eq:1RSBLockedAlphaDerivative} notice how the zero 1RSB entropy line intersects the locking line with zero slope.}
\label{fig:largeMphaseB}
\end{figure}
Using the definitions of $W_S$ and $W_E$ in~\eqref{eq::definitionsW} we find
\begin{subequations}
\begin{align}
	W_S&= 1-c_S+m(c_S-m_S^2)\to w_S(x)=\frac{1-\tanh^2H_S^\star}{1-\delta\hat p\,(1-\tanh^2H_S^\star)}\,, \\
	W_E &= \ell'_E+m(c_E-m_E^2)\to w_E(x)=\frac{\ell'(H_E^\star)}{1-\delta q\,\ell'(H_E^\star)}\,.
\end{align}
\end{subequations}
Finally, the quantities $F_S''(0)$ and $F_E''(0)$ defined in~\eqref{eq:fullRSBOuterCurvatures} become 
\begin{subequations}
\begin{align}
	F_S''(0) &= 1+(m-1)p-(m-y)q\to1+(y-1)p+\delta q \\
	F_E''(0) &\to\langle w_E\rangle_E+y\,\langle\ell^2(H_E^\star)\rangle_E=\langle w_E\rangle_E+y\,\hat q/\alpha
\end{align}
\end{subequations}
where we used the saddle point Eq.~\eqref{eq:sym1RSBhatqEq} and $\langle m_E\rangle_E=0$ which holds for the SBP. The Type-I~\eqref{eq:fullRSBLowerCriterion} and the Type-II~\eqref{eq:fullRSBUpperGardnerCriterion} lines therefore become
\begin{subequations}
\label{eq:largeMstability}
\begin{align}
	\text{Type I:}&\qquad
	1=\alpha\left[\bigl(1+(y-1)p+\delta q\bigr)\left(\langle w_E\rangle_E+\frac{y\,\hat q}{\alpha}\right)\right]^2,\\
	\text{Type II:}&\qquad
	1=\alpha\,\langle w_S^2\rangle_S\,\langle w_E^2\rangle_E\,.
\end{align}
\end{subequations}

\subsection{Phase diagrams at \texorpdfstring{$m=\infty$}{m = infinity}}
\label{sec:largeMphase}

Figures~\ref{fig:largeMphaseA} and~\ref{fig:largeMphaseB} show the phase diagrams at $m=\infty$ for $\kappa=0.5$, $0.8$ and for $\kappa=1.1$, $2.25$. The colour of a region denotes the phase: locked 1RSB (violet) and near-locked 1RSB (aqua), where the 1RSB solution is stable; fRSB (sand); UNSAT (gray), above the SAT/UNSAT transition (black dotted line). The teal, red and purple lines are the Type-I and Type-II (Gardner) instability lines of the 1RSB solution and the locking line $q=p$, respectively. They are solid where they bound a stable 1RSB phase, and dashed where they enter the fRSB region: there the 1RSB solution no longer describes the equilibrium, and these lines are unphysical. Above the black dashed line the equilibrium 1RSB entropy is negative (hatched region) and there are no $m$-cliques at overlap $p$ (OGP gap). The minimum in $\alpha$ of this curve intersects the locked line and denotes the locked OGP transition (star). The blue dash-dotted line is the zero-entropy line of the annealed estimate at $m=\infty$, Eq.~\eqref{eq:phiAnnInfMain}. For $\kappa\geq\kappa_\star$ it lies above SAT at every $p>0$ and reaches it only as $p\to0$, so that in Fig.~\ref{fig:largeMphaseB} it is visible only at the left edge of the panels.

\bibliography{biblio}
\nolinenumbers
\end{document}